\documentclass[a4paper,fleqn]{cas-sc}

\usepackage[numbers,sort&compress]{natbib}
\usepackage{amsmath,amssymb}
\usepackage{booktabs}
\usepackage{graphicx}
\usepackage{xcolor}
\usepackage{url}
\usepackage{listings}
\usepackage{tikz}
\usetikzlibrary{arrows.meta,positioning,fit,backgrounds}

\lstdefinestyle{py}{
  language=Python,
  basicstyle=\ttfamily\footnotesize,
  keywordstyle=\color{blue!60!black}\bfseries,
  commentstyle=\color{green!45!black}\itshape,
  stringstyle=\color{orange!65!black},
  breaklines=true,
  columns=fullflexible,
  showstringspaces=false,
  frame=single,
  xleftmargin=0.4em,
  framexleftmargin=0.4em,
  aboveskip=0.6em,
  belowskip=0.6em
}
\lstdefinestyle{plain}{
  basicstyle=\ttfamily\footnotesize,
  breaklines=true,
  columns=fullflexible,
  showstringspaces=false,
  frame=single,
  xleftmargin=0.4em,
  framexleftmargin=0.4em,
  aboveskip=0.6em,
  belowskip=0.6em
}

\newcommand{\pqk}{\texttt{PyQuantumKit}}
\newcommand{\pqkrun}{\texttt{pyquantumkit-run}}

\newcommand{\ket}[1]{|#1\rangle}
\newcommand{\bra}[1]{\langle#1|}

\begin{document}
\let\WriteBookmarks\relax
\def\floatpagepagefraction{0.8}
\def\textpagefraction{0.15}

\shorttitle{PyQuantumKit}
\shortauthors{P. Long and W. Sun}

\title[mode=title]{PyQuantumKit: Portable quantum programming across heterogeneous software stacks and hardware architectures}

\author[1]{Peixun Long}
\credit{Methodology, Software, Validation, Investigation,
  Data curation, Visualization, Writing -- review \& editing}

\author[1]{Wei Sun}
\cormark[1]
\ead{sunwei@ihep.ac.cn}
\credit{Conceptualization, Software, Validation, Writing -- original draft, Writing -- review \& editing}

\affiliation[1]{organization={Institute of High Energy Physics, Chinese Academy of Sciences},
  addressline={Yuquan Road 19B},
  city={Beijing},
  postcode={100049},
  country={People's Republic of China}}

\cortext[1]{Corresponding author}

\begin{abstract}
Cross-platform quantum computing requires both portable circuit construction
and consistent interpretation of measurement outcomes. We present PyQuantumKit, 
an open-source Python framework that combines a platform-neutral intermediate representation, 
extensible backend adapters, high-level quantum data types and
a unified execution interface. It also supports symbolic and numerical circuit verification, 
and protocol-tagged result normalization reconciles differences in bit order and cloud quantum processors's data formats.
We evaluate the framework using exact algebraic checks and five representative
workloads: GHZ-state preparation, quantum-kernel estimation, transverse-field Ising model Trotter evolution, 
$\mathbb{Z}_2$ lattice gauge theory with matter and quantum integers representation. 
The evaluation were executed without code modification on 14 processors spanning superconducting, photonic,
trapped-ion and neutral-atom architectures across five quantum cloud platforms.
By separating scientific programs from backend implementation, PyQuantumKit reduces
frontend rewriting and measurement parsing ambiguity 
and provides a practical basis for reproducible quantum computing experiments.
\end{abstract}


\maketitle

\section*{Program summary}
\noindent
\textit{Program title}: PyQuantumKit \\
\textit{CPC Library link to program files}: \\
\textit{Developer's repository link}: \url{https://github.com/hiquarc/PyQuantumKit} and \url{https://github.com/hiquarc/pyquantumkit-run} \\
\textit{Licensing provisions}: MIT license \\
\textit{Programming language}: Python 3.10+ \\
\textit{Nature of problem}:
Contemporary quantum computing ecosystems are fragmented across incompatible software development kits (SDKs), intermediate assembly dialects, cloud job submission APIs and measurement conventions. Transferring a scientific calculation across cloud ecosystems such as IBM Qiskit \cite{JavadiAbhari2024}, Origin Quantum \cite{Dou2022,OriginQCloud}, BAQIS Quafu \cite{QuafuRL2023,QuafuCloud}, China Telecom TianYan \cite{TianYanCloud} or China Mobile WuYue \cite{WuYueCloud} typically forces users to rewrite circuit-construction code and maintain ad hoc post-processing scripts. Moreover, measurement results are not returned in a consistent format. Platforms differ in the position of qubit~0 within bit strings, the encoding of outcomes (including integer counts, floating-point probabilities and zero-padded decimal strings), and whether results contain only the measured bits or full-chip registers.  In addition, gate-level interfaces lack structured domain abstractions such as integers, or data structures, entangling low-level bit bookkeeping with physical observable extraction. \\
\textit{Solution method}:
\pqk{} decouples scientific program semantics from target execution through a closed-loop architecture. In the core package (\texttt{pyquamtumkit}), both circuit-level development and quantum programming with quantum types will be compiled into a platform-independent intermediate representation (IR): \texttt{CircuitIO} object. Then, the IR can be translated into the code of target quantum platforms/SDKs according to extensible translation scripts.
The companion execution engine (\texttt{pyquantumkit-run}) provides a single \texttt{run()} entry point controlled via runtime flags (\texttt{-provider}, \texttt{-backend}, \texttt{-shots}), validates device availability, normalizes heterogeneous quantum cloud outputs into a canonical \texttt{RunResult} tagged with its active bit-order protocol, and automatically decodes measured bit strings back into structured Python values. \pqk{} supports the following SDKs and languages: IBM Qiskit, Origin Quantum pyqpanda3, BAQIS Quafu pyquafu, TianYan cqlib, OpenQASM~2.0 \cite{Cross2017}, OriginIR, Q\# \cite{Svore2018} and isQ \cite{Guo2023isQ}. \\
\textit{Additional comments including restrictions and unusual features}:
\pqk{} intentionally complements rather than replaces vendor-specific hardware compilers: physical qubit mapping, SWAP routing, native-gate synthesis and pulse calibration remain delegated to the target SDK or cloud service. Mid-circuit measurement, classical feed-forward and pulse-level control are not currently supported.  Core \texttt{PyQuantumKit} keeps minimal pure-Python scientific dependencies, while cloud and simulator SDKs are isolated as optional extras in \texttt{pyquantumkit-run}. Cloud execution authenticates via the environment variable \texttt{PK\_API\_KEY} or \texttt{-api-key-file} command line argument. Documentation is hosted at \url{https://pyquantumkit.readthedocs.io/en/}.

\section{Introduction}
\label{sec:introduction}

Noisy intermediate-scale quantum (NISQ) processors spanning superconducting circuits, photonic networks, trapped ions and neutral-atom arrays now enable experimental studies of multipartite entanglement, non-equilibrium many-body dynamics and quantum-enhanced machine learning \cite{Preskill2018,Altman2021,Bharti2022,Havlicek2019,DiMeglio2024}. Because each hardware technology has different qubit connectivity, native interactions, coherence times and readout characteristics, executing the \emph{identical} quantum algorithm across multiple hardware architectures and ideal simulators has become central to credible validation in computational physics. Such cross-architecture experiments are scientifically interpretable only when differences introduced by frontend circuit rewriting and post-hoc data parsing are strictly eliminated.

In practice, however, running a single quantum program across heterogeneous quantum cloud services remains surprisingly fragile. Existing software tools address important but partial layers of this problem. Vendor-centric and general-purpose SDKs---such as Qiskit~\cite{JavadiAbhari2024}, Cirq~\cite{Cirq2018}, QPanda~\cite{Dou2022}, pyquafu~\cite{QuafuRL2023} and cqlib~\cite{TianYanCloud}---expose distinct circuit objects, gate conventions and cloud submission workflows. Compiler infrastructures such as t$|$ket$\rangle$ \cite{Sivarajah2021}, ProjectQ \cite{Steiger2018} and XACC \cite{McCaskey2020} provide powerful retargetable circuit transformations, while PennyLane \cite{Bergholm2018} unifies differentiable hybrid workflows through device plugins, and domain-specific languages such as Q\# \cite{Svore2018} and Silq \cite{Bichsel2020} introduce higher-level quantum abstractions. Yet three practical barriers continue to impede write-once, run-anywhere computational physics experiments 
across international and regional quantum cloud platforms:

\begin{enumerate}
  \item \textbf{The extensibility of quantum platform supporting.}
  Each SDK can only support a portion of quantum cloud platforms and quantum hardware, which depends entirely on the vendors. This means that developers still need to write code on several different SDKs, and additional effort is required when migrating existing code into a new quantum platform.

  \item \textbf{The format consistency of execution results.}
  By using unified quantum programming languages or SDKs (such as wide-used OpenQASM~\cite{Cross2017} or Qiskit~\cite{JavadiAbhari2024}), we can develop a semantically cross-platform quantum circuit which can be parsed and executed on different quantum platforms. However, the format of execution results from different platforms are still inconsistent.
  For instance, Qiskit and QPanda place qubit of index 0 at the right-most character of a bit string (big-endian string indexing), whereas local pyquafu and TianYan's cqlib place qubit of index 0 at the left-most character (little-endian indexing). Even within a single platform, conventions can shift between local and cloud execution paths depending on the server-side compiler selected. Furthermore, real-world cloud backends return incompatible data schemas---ranging from integer shot histograms and floating-point probability  vectors to zero-padded decimal outcome keys and full-chip bit strings wider than the measured classical register. Without explicit protocol tracking and  measurement results normalization, identical bit strings decode silently into erroneous results.
  Therefore to develop practical cross-platform scientific computing applications, the format consistency of execution results is important.

  \item \textbf{Gap between high-level physical models and qubits.}
  In lattice gauge theories, spin chains and quantum arithmetic, physical degrees of freedom naturally organize into structured entities---fermionic matter sites, gauge links, multi-qubit registers and signed or unsigned integers---rather than flat qubit indices. Existing gate-level portability layers force physicists to flatten these abstractions manually into integer wire indices and hand-code endianness-dependent bit slicing during data analysis, tightly coupling the physical model to a specific backend's output format.
\end{enumerate}

We address these challenges with \pqk{} and its companion execution engine \pqkrun{} (\texttt{pqk\_run} for short), an open-source Python toolkit that enables the construction, symbolic verification and execution across local simulators and diverse quantum hardware architectures without modification and preserving the uniform output format. \pqk{} establishes a semantically invariant software layer above various vendors' quantum platforms, SDKs and compilers. It is an extensible consolidator of quantum SDKs, rather than the competitor of them.
Table~\ref{tab:comparison} summarizes how \pqk{} complements representative quantum software frameworks.

\begin{table}[t]
\caption{Architectural comparison of \pqk{} (with \texttt{pqk\_run}) against representative quantum software frameworks and languages. ``Closed-loop decoding'' denotes automatic, endianness- and schema-normalized reconstruction of structured program-level variables from heterogeneous backend outputs. ``Multi-modality cloud'' denotes access to multiple hardware technologies through a unified cloud interface; for \pqk{}, such execution is demonstrated without source changes across superconducting, photonic, trapped-ion and neutral-atom QPUs.}
\label{tab:comparison}
\footnotesize
\begin{tabular*}{\tblwidth}{@{\extracolsep{\fill}}lccccc@{}}
\toprule
Framework / Language & \makecell[c]{Composite\\quantum types} & \makecell[c]{Symbolic\\unitary check} & \makecell[c]{Multi-target\\code export} & \makecell[c]{Order of \\ results} & \makecell[c]{Multi-modality\\cloud} \\
\midrule
Qiskit \cite{JavadiAbhari2024} & No & Numerical & OpenQASM & Fixed order & Via plugins \\
PennyLane \cite{Bergholm2018} & No & Numerical & OpenQASM & Fixed order & Via plugins \\
t$|$ket$\rangle$ \cite{Sivarajah2021} & No & Numerical & QASM / SDKs & Fixed order & Via extensions \\
QPanda / Quafu / cqlib \cite{Dou2022,QuafuRL2023,TianYanCloud} & No & Numerical & QASM / QCIS & Vendor-specific & Single-vendor \\
Q\# \cite{Svore2018} & Yes (DSL) & No & QIR & Backend-specific & Via Azure Quantum \\
Silq \cite{Bichsel2020} & Yes (DSL) & No & No & No & No \\
\textbf{\pqk{}} & \textbf{Yes (Python)} & \textbf{Yes (\texttt{SymPy})} & \textbf{Extensible} & \textbf{Yes (protocol)} & \textbf{Extensible} \\
\bottomrule
\end{tabular*}
\end{table}

The main contributions of this work are fourfold:
\begin{itemize}
    \item \textbf{The main package to develop cross-platform quantum programs.}

    We develop \pqk{}, the main package to support the development for cross-platform quantum programs. It supports two Programming paradigms: circuit-level development and quantum programming with Qtypes. It contains several software modules to accomplish the required functions, including compiling quantum programs with Qtypes into quantum circuits, platform-independent intermediate representation of circuits, code translation into target platforms, result normalization and interpretation.

    \item \textbf{The companion package to deal with cross-platform execution and results consistency.}
    
    \pqkrun{} provides the unified interface to select local simulators or cloud QPUs entirely at run time via command-line or keyword arguments, performs live catalog validation where supported, reconciles heterogeneous count, probability, decimal-key and chip-register formats, and attaches explicit endianness metadata (\texttt{RunResult.protocol}) to every measurement record.
  
    \item \textbf{Cross-architecture validation experiments across various physical QPUs.}
    
    We validate \pqk{} using exact local simulators, and an extensive hardware evaluation spanning various quantum processors across five cloud providers---Origin Quantum, BAQIS Quafu, China Telecom TianYan, China Mobile WuYue and Open Quantum---covering superconducting, photonic, trapped-ion and neutral-atom technologies across various physics and machine learning benchmarks.
\end{itemize}

  

The remainder of this paper is organized as follows. Section~\ref{sec:mainsoft} details the architecture design and functions of the \pqk{}. Section~\ref{sec:execution} describes the unified execution model and cross-cloud measurement-result normalization. Section~\ref{sec:applications} evaluates GHZ states, quantum kernels, transverse-field Ising models, $\mathbb{Z}_2$ lattice gauge theories and quantum integers on local simulators and on quantum hardware spanning four architectures. Section~\ref{sec:discussion} examines scope and methodological implications, and Section~\ref{sec:conclusion} concludes.

\section{The PyQuantumKit Software}
\label{sec:mainsoft}

This section details the mainbody of PyQuantumKit software. We will introduce the overall software architecture first, and then detail the important modules of the software.

\subsection{Overall software architecture}
\label{subsec:arch}

To keep core circuit manipulation lightweight while accommodating diverse vendor SDKs, the PyQuantumKit software is organized into two cleanly decoupled Python packages: \texttt{pyquantumkit} and \texttt{pyquantumkit-run} (\texttt{pqk\_run} for short).
Package \texttt{pyquantumkit} concentrates on quantum programming and code generation, whereas package \texttt{pqk-run} is designed for executing the code generated by \texttt{pyquantumkit} on target quantum platforms.



\begin{figure}[t]
    \centering
    \includegraphics[width=\linewidth]{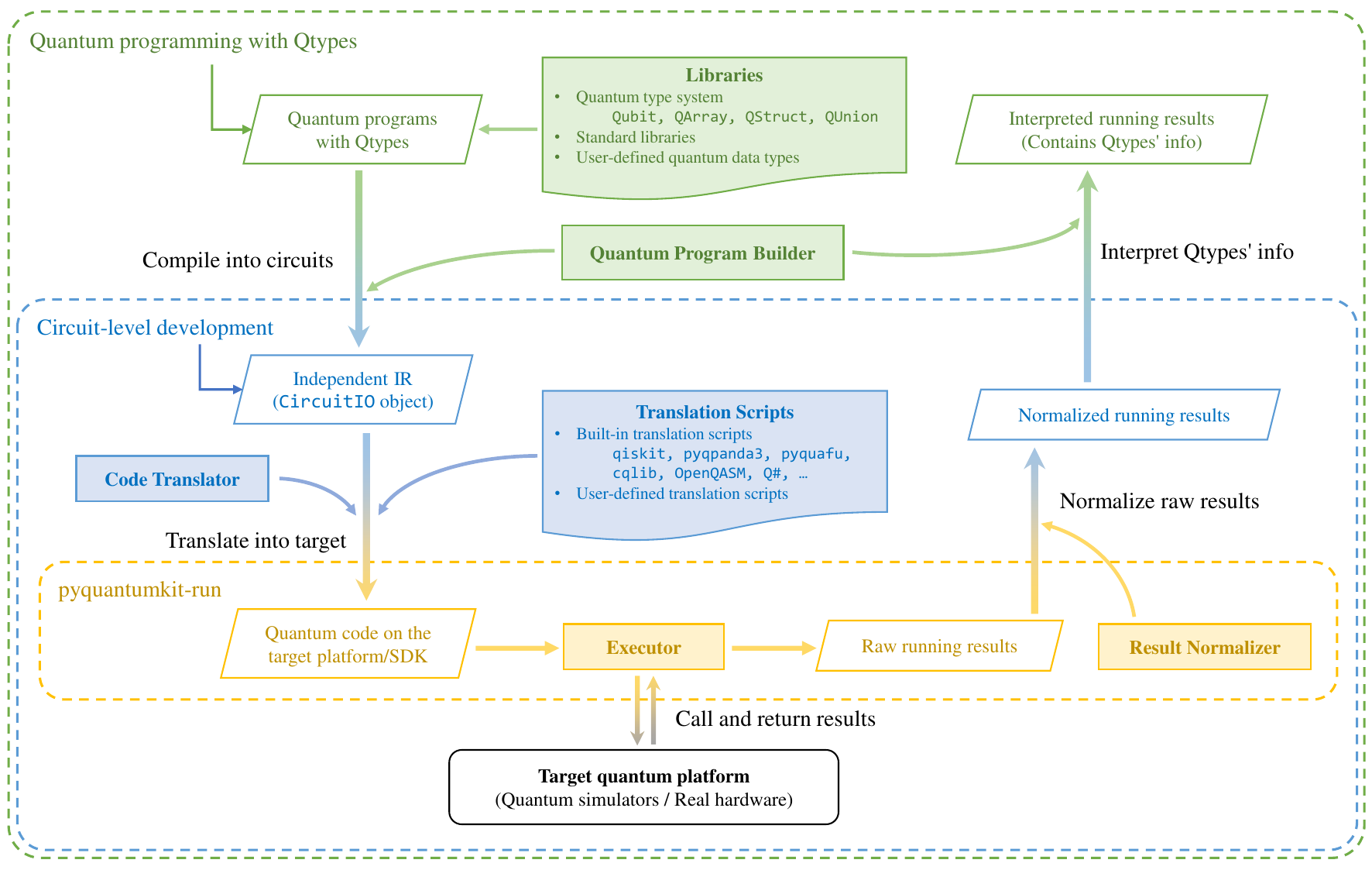}
    \caption{The overall architecture of PyQuantumKit software. The yellow part is about \texttt{pyquantumkit-run}, the blue part is about circuit-level development and the green part is about quantum programming with Qtypes. The parallelogram shaped nodes represent data (code or results), and the colored-background rectangle nodes represent the software modules of PyQuantumKit.}
    \label{fig:arch}
\end{figure}

Figure~\ref{fig:arch} illustrates the overall software architecture and the data flow in the software. The part of package \texttt{pqk-run} is colored yellow, and package \texttt{pyquantumkit} is associated with the part of green and blue. The parallelogram shaped nodes represent data (code or results), and the colored-background rectangle nodes represent the software modules of PyQuantumKit. PyQuantumKit supports two development paradigms: (1) \textit{Circuit-level development}, as the blue part in Figure~\ref{fig:arch}; (2) \textit{Quantum programming with Quantum Types (Qtypes)}, as the green part in Figure~\ref{fig:arch}.

Circuit-level development is to write a quantum circuit using quantum gates. PyQuantumKit provides an intermediate representation (IR) to represent quantum circuit which is independent to concrete quantum SDK. PyQuantumKit also provides a \textit{Code Translator} module and corresponding \textit{Translation Scripts}. The code translator is able to translate the IR into the code on concrete quantum platforms (such as Qiskit or OpenQASM) according to the given translation scripts. The independent IR shields the differences of supporting gates between diverse vendors' SDK, allowing developers to write portable quantum circuits.

Quantum programming with Qtypes is a more high-level development paradigm than circuit-level development, just like the high-level language is to the assembly language. PyQuantumKit provides a \textit{quantum type system} and some \textit{libraries}, allowing developers to construct data types on qubits to avoid use the naked qubits. The \textit{Quantum Program Builder} module is used for compiling the quantum programs with Qtypes into the IR of quantum circuits. The module is also able to interpret the circuit-level running results (e.g., the \texttt{dict} with form \texttt{\{0/1 string : count\}} ) according to the data types and structures of the original quantum program, recovering the information about the data structures. The quantum programming with Qtypes makes it convenient to represent complex physical models in quantum computing.

The remaining part of this section will detail the modules and functions of the main body of PyQuantumKit software (package \texttt{pyquantumkit}). The execution of quantum programs (package \texttt{pqk-run}) will be introduced in Section~\ref{sec:execution}.

\subsection{Circuit-level development}
\label{subsec:circuit-level}

In order to implement the circuit-level development, PyQuantumKit provides an intermediate representation (IR) independent of concrete quantum SDKs, and a code translator module with corresponding translation scripts.

\subsubsection{\texttt{CircuitIO} \, class}

The IR is constructed as a Python class: \texttt{CircuitIO}, which is easier to be operated than plain text code. A \texttt{CircuitIO} object supports the following types of operations:


\begin{itemize}
    \item Gate and measurement applying:
    \texttt{CircuitIO} class provides \texttt{apply\_gate()} and \texttt{apply\_measure()} methods to insert a quantum gate or measurement operation into the quantum circuit. The gate is given by a name string, and it allows the use of different name string (alias) to represent the same gate. For example, strings \texttt{"ccx"}, \texttt{"CCNOT"} and \texttt{"Toffoli"} represent the same gate. These two methods accept a index list parameter to specify the applied qubits and a optional list parameter to specify the classical parameters if needed (such as rotation angles of $R_x$ gate or the index list of classical bits to store the measurement results).

    \item Circuit inversion and composition:
    Method \texttt{inverse()} generate the inverse circuit (Hermitian conjugate) of the \texttt{CircuitIO} object and replace. The Hermitian conjugate of every gate will be calculated automatically and the order of gates will be reversed. \texttt{CircuitIO} class also allows to insert a \texttt{CircuitIO} object into another one, implementing the modular composition of quantum circuits.
    

    \item Code export:
    With the aid of code translator module and translation scripts, the quantum circuit in a \texttt{CircuitIO} object can be translated into the code of target quantum SDKs. It allows two types of code exports: (1) export into plain text; (2) export the circuit into the circuit object of the target quantum SDK (e.g., \texttt{QuantumCircuit} object in Qiskit).

  

\end{itemize}

For portability, PyQuantumKit maintains a set of canonical names of supported gates and ensures that the names in the set is valid to be used for calling \texttt{apply\_gate()} method. In order to support aliases, the original name string will be converted into canonical name when calling \texttt{apply\_gate()}. The canonical names of supported gates are as following:

\begin{itemize}
    \item Single-qubit gates: \texttt{I}, \texttt{X}, \texttt{Y}, \texttt{Z}, \texttt{S}, \texttt{SD} ($S^\dagger$ gate), \texttt{T}, \texttt{TD} ($T^\dagger$ gate), \texttt{SX} ($\sqrt{X}$ gate), 
    \texttt{SXD} ($\sqrt{X}^\dagger$ gate).

    \item Single-qubit rotation gates: \texttt{RX}, \texttt{RY}, \texttt{RZ}, \texttt{U1} ($P$ gate), \texttt{U3} (general single-qubit gate).

    \item Two-qubit gates: \texttt{CX} (CNOT gate), \texttt{CY}, \texttt{CZ}, \texttt{SW} (SWAP gate), \texttt{ISW} (iSWAP gate), \texttt{CS} (Controlled-S gate), 
    \texttt{CSD} (Controlled-$S^\dagger$ gate).

    \item Two-qubit rotation gates: \texttt{CRX} (Controlled-$R_x$ gate), \texttt{CRY}, \texttt{CRZ}, \texttt{CU1}, \texttt{RXX}, \texttt{RYY}, \texttt{RZZ}.

    \item Three-qubit gates: \texttt{CCX} (Toffoli-gate), \texttt{CSW} (Fredkin gate / Controlled-SWAP gate), \texttt{CCZ}.
\end{itemize}

\subsubsection{Code Translator and Translation Scripts}

\textit{Code Translator} module is designed for translating IR (\texttt{CircuitIO} object) into the target quantum SDKs, and the translation rules are described by \textit{Translation Scripts}. This architecture guaranteed the extensibility of translation targets. PyQuantumKit contains several built-in translation scripts, as shown in Table~\ref{tab:targets}, and it also allows users to write user-defined translation scripts to support more quantum languages or SDKs.

PyQuantumKit provides two types of translations: (1) translate into plain text code, and (2) translate into the operations for circuit objects on the target Python-based quantum SDKs. These two types of translations correspond to the two types of code exports of \texttt{CircuitIO} class. As Table~\ref{tab:targets} shows, targets of Python-based SDKs support both two translation types, whereas targets of standalone lanugages only support translating into plain text code. The translation rules are described by translation scripts, which are executable Python's source file (\texttt{.py}). PyQuantumKit defines a group of \textit{actions} to describe how to finish the translation (such as \texttt{IMPORT}, \texttt{DECLARE} and \texttt{APPLY}), as well as a group of \textit{constants} used in translation (such as \texttt{PROTOCOL}, the results' bit order of the target platform, as the column "Native bit order" in Table~\ref{tab:targets}). Each quantum SDK/language corresponds to one script file.

PyQuantumKit ensures that all supported gate names can be correctly translated into the target platform. However, a concrete quantum platform may not support some gates. Thus, PyQuantumKit will translate the gates which are not supported on the target platform into the equivalent composition of supported gates. For example, \texttt{pyqpanda3} does not support $\sqrt{X}$ and $\sqrt{X}^\dagger$ gate, so the applying of $\sqrt{X}$ and $\sqrt{X}^\dagger$ gate will be translated as the applying of equivalent $HSH$ and $HS^\dagger H$, respectively. This equivalence transform rules are written in the translation script.

\begin{table}[t]
\caption{The built-in translation targets in \texttt{pyquantumkit}~v0.2.2. There are two native bit orders: \texttt{`r'} means the right-most bit corresponds to the qubit of index 0, whereas \texttt{`l'} means the left-most bit corresponds to the qubit of index 0.}
\label{tab:targets}
\begin{tabular*}{\tblwidth}{@{\extracolsep{\fill}}clccc@{}}
\toprule
Type & Target & Operate SDK's circuits & Export plain text code & Native bit order \\
\midrule
\multirow{4}{*}{ \makecell{Python-based \\ SDKs} } & qiskit & Yes & Yes & right (\texttt{r}) \\
& pyqpanda3 & Yes & Yes & right (\texttt{r}) \\
& pyquafu & Yes & Yes & left (\texttt{l}) \\
& cqlib & Yes & Yes & left (\texttt{l}) \\
\midrule
\multirow{4}{*}{ \makecell{ Standalone \\ languages } } & OpenQASM~2.0 & --- & Yes & --- \\
& OriginIR & --- & Yes & --- \\
& Q\# & --- & Yes & --- \\
& isQ & --- & Yes & --- \\
\bottomrule
\end{tabular*}
\end{table}

\subsection{Quantum programming with Qtypes}
\label{subsec:high-level}

In order to implement the quantum programming with Qtypes, PyQuantumKit provides a \textit{quantum type system} (Qtypes) based on Python's object-oriented mechanism. A quantum data type can be described as a Python class, and developers can write the quantum programs with Qtypes using Python's syntax. PyQuantumKit also provides \textit{quantum program builder} module to compile the quantum program into the IR of quantum circuit (\texttt{CircuitIO} object), and interpret the circuit-level running results (e.g., the \texttt{dict} with form \texttt{\{0/1 string : count\}} ) according to the data types and structures of the original quantum program, recovering the information about the data structures.

\subsubsection{Quantum type system}
The type system of a classical high-level programming language contains basic types (such as \texttt{int}, \texttt{float} and \texttt{bool}) and composite types (such as \textit{array}, \textit{struct} and \textit{union}). A complex data type can be constructed by properly composing the basic types. Referring the type system of C language, we construct the quantum type system of PyQuantumKit:

\begin{itemize}
    \item \textbf{\texttt{Qubit}: the unique basic quantum type}

    \texttt{Qubit} type is the unique basic quantum type in PyQuantumKit, which represents a quantum variable (\textit{qvar}) of single qubit. Compared with circuit-level development, \texttt{Qubit} variables can be named rather than just an index.

    \item \textbf{\texttt{QArray}: the array of qvars}

    \texttt{QArray} type represents an array of qvars with same Qtype (\texttt{Qubit} or other Qtype). PyQuantumKit allows to define nested quantum types. For example, a two-dimensional qubit array is the array of a qubit array. If the basis qvar has $n$ qubits and the length of array is $l$, then the array consists of $nl$ qubits.

    PyQuantumKit also provides the specialized type of quantum array: \texttt{QubitArray}, which is more convenient to use and provides some specific methods about the semantics of qubit array.

    \item \textbf{\texttt{QStruct}: the composite type consists of several qvars}

    \texttt{QStruct} type represents the composition of several qvars, each of them is called \textit{field}, just like the \textit{struct} in C language. A \texttt{QStruct} type is defined as a Python class. Its fields are defined as the member variables and can be accessed via the name.

    PyQuantumKit also provides \texttt{QTuple}, a special \texttt{QStruct} whose fields are non-named and accessed via index rather than the name.

    \item \textbf{\texttt{QUnion}: qvars with overlapping qubits to economize qubits}

    \texttt{QUnion} type is also consists of several qvars fields but they have overlapping qubits, just like the \textit{union} in C language. Owing that the qubits are currently scarce, it is necessary to provide a mechanism to economize qubits.
\end{itemize}

Developers can construct complex data types containing quantum data by the quantum type system. For instance, some quantum algorithms deal with integers on qubits, such as Shor's factoring algorithm. It requires to represent integers on qubits. Traditionally, we use the naked qubits to represent each bit of the integer, and the arithmetic operation is hard to be written. By adopting the quantum type system, we can specially design a quantum data type about integers (e.g., named \texttt{QuInt}) and write the code about arithmetic operations. Then the quantum applications about integers are able to be developed more convenient using \texttt{QuInt}.

In the NISQ era, the number of qubits available on quantum hardware is relatively small (a few dozen), so operation on the naked qubits just like assembly language seems still suffice. However, as the number of qubits further increases in the future, the programming paradigm of operating qubits directly will face a bottleneck. The quantum type system may be one of the solutions of the bottleneck. In fact, for the quantum applications for sciences,  the quantum type system also makes it convenient to represent complex physical models in quantum computing.

\subsubsection{Quantum program builder}

\textit{Quantum program builder} module designed for compiling quantum programs with Qtypes into quantum circuits (\texttt{CircuitIO} objects) and interpreting the circuit-level running results to recover the information about quantum variables.

\vspace{1mm}
\noindent \textbf{Compilation.}
In order to compile quantum programs with Qtypes into quantum circuits, quantum program builder module needs to execute the following tasks:

\begin{itemize}
    \item \textbf{Qubits allocation when declare qvars.}
    Quantum programs with Qtypes requires the declaration of quantum variables (qvars). Quantum program builder module will allocate the qubits for all declared qvars, recording the associated indexes of qubits for each qvar. This process will be executed recursively along the type structures of the qvar, i.e., allocate and index qubits for the sub-variables (elements in \texttt{QArray} or fields in \texttt{QStruct} and \texttt{QUnion}). As a result, PyQuantumKit is able to finish the qubits allocation no matter how complex the nested quantum types are.

    \item \textbf{Map the operations into correct qubits.}
    Quantum programs is described by appropriate quantum operations on qvars (gates or high-level encapsulated operations). After the accomplish of qubits allocation, these operations on qvars will be mapped into the gate-level operations on practical qubits, and the indexes of qubits are able to be correctly mapped.

    \item \textbf{Cbits allocation to collect measurement results.}
    Measurements are used for extracting quantum information into the classical one. In order to collect measurement results, it is also necessary to allocate some classical bits (cbits) and record the corresponding relationship among qvars, qubits and cbits. This information will be used in the subsequent result interpretation process.
\end{itemize}

For instance, \texttt{QuInt} is a quantum type about an unsigned integer on qubits in PyQuantumKit's standard libraries. When declare a \texttt{QuInt} variable, we need to specify the number of qubits $n$, and then this variable will be allocated for $n$ qubits in the compiled circuit. \texttt{QuInt} provides some methods about integer operations, such as \texttt{create\_classical\_value()} to generate a state of $\ket{x}$, where $x$ is a given integer (binary string representation); and \texttt{create\_two\_value\_superposition()} to generate a state of $\frac{1}{\sqrt{2}}\left(\ket{x}+\ket{y}\right)$, where $x$ and $y$ are two given integers. The calling of these methods will be mapped into the gate applying on the appropriate qubits in the compiled circuit during the compilation. When measure a \texttt{QuInt} variable, it will allocate $n$ cbits to collect the measurement results and the qubits and cbits are in one-to-one correspondence.

\vspace{1mm}
\noindent \textbf{Interpretation.}
In order to interpret running results, the information in the compilation will be used. When input a \texttt{dict} about circuit-level running results (with form \texttt{\{0/1 strings : counts}\}), quantum program builder module will analyze the \texttt{0/1} strings in the results according to the recorded corresponding relationship among qvars, qubits and cbits. Next, it will interpret each \texttt{0/1} string according to the pre-written interpretation subroutines. In fact, every quantum type has a subroutine to describe how to interpret the running results which is a part of the definition of the quantum type.

\begin{figure}[t]
    \centering
    \includegraphics[width=\linewidth]{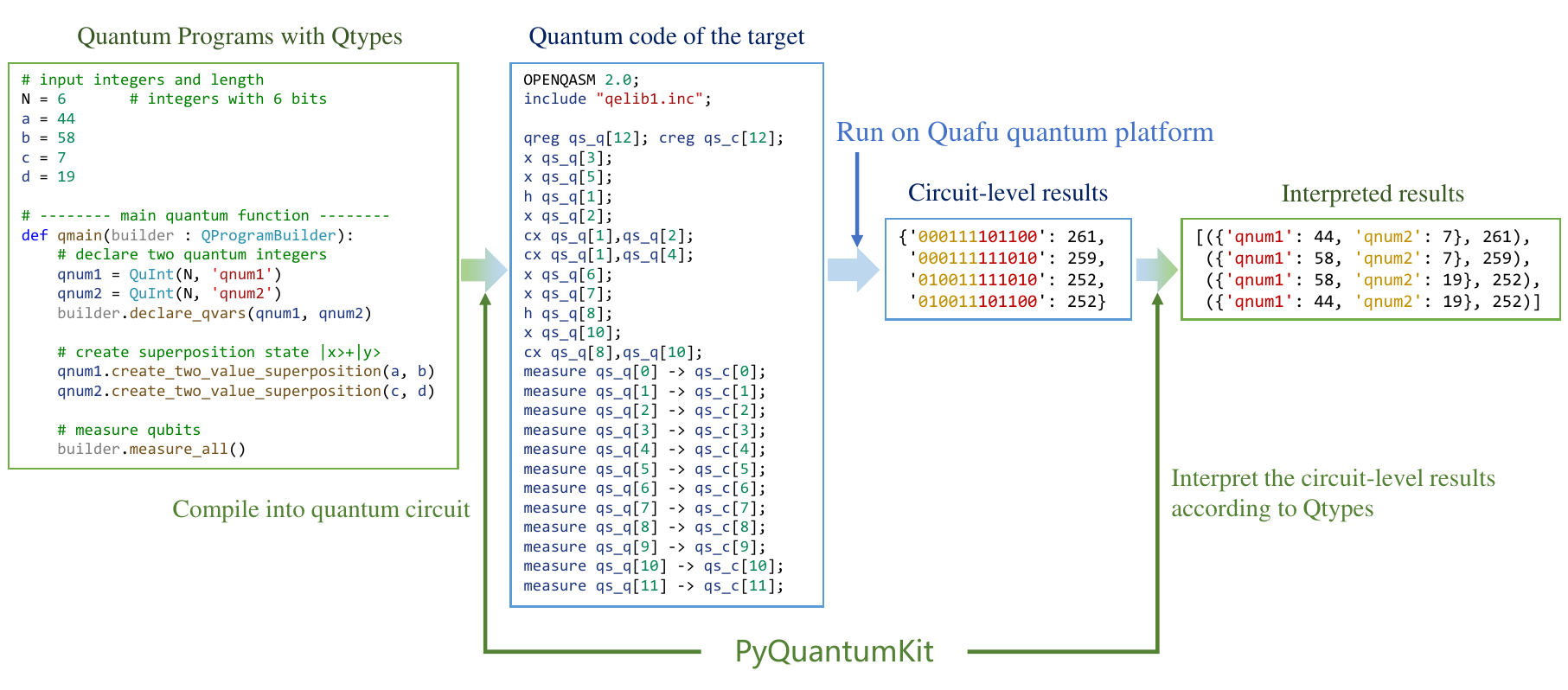}
    \caption{The data flow of compilation and interpretation. A quantum program with two \texttt{QuInt} variables can be compiled and translated into the quantum code of target, and the results of \texttt{0/1} strings can be interpreted as two integers. The program is to generate the quantum state of $\frac{1}{\sqrt{2}}\left(\ket{44}+\ket{58}\right) \otimes \frac{1}{\sqrt{2}}\left(\ket{7}+\ket{19}\right)$ and then measure it. The yellow and red of texts in results mark the corresponding relationship between cbits and qvars.}
    \label{fig:quint-example}
\end{figure}

Continuing with the previous instance of \texttt{QuInt}, an interpretation subroutine is included in the definition of \texttt{QuInt}, which interprets the \texttt{0/1} string into an integer (as the binary representation). Figure~\ref{fig:quint-example} shows the overall data flow (code and results) in the processes of compilation and interpretation for a quantum program with two \texttt{QuInt} variables. A developer write a quantum program with Qtypes using PyQuantumKit with Python's syntax. Using quantum program builder module and code translator module of PyQuantumKit, the quantum program can be compiled and translated into the code to describe the quantum circuit on the target platform (such as OpenQASM 2.0 as in Figure~\ref{fig:quint-example}). The code can be executed on the target platform (such as Quafu as in Figure~\ref{fig:quint-example}) and then a circuit-level results is returned. Then, the developer can use quantum program builder module to interpret the circuit-level results, recovering the \texttt{0/1} strings into two integers. We can see that compared with the circuit-level development, writing quantum programs with Qtypes is more intuitive for developers and the (interpreted) results are more readable.

\subsection{Additional features}
PyQuantumKit also provides some utility tools to facilitate the quantum development.

\subsubsection{Symbolic representation and circuit verification}
PyQuantumKit provides a symbol module (\path{pyquantumkit.symbol}), which is implemented based on the SymPy library and is used to construct the matrix representation of quantum circuits.

\begin{itemize}
    \item The \path{pyquantumkit.symbol.gate} module provides the matrix representation of basic gates (based on the \texttt{sympy.Matrix} class).
    \item The \path{pyquantumkit.symbol.qstate} module provides the vector representation of basic quantum states (including ket representation, bra representation, and density matrix representation).
    \item The \path{pyquantumkit.symbol.circuit} module provides several functions for constructing the matrix representation of quantum circuits.
\end{itemize}

Developers can use this module to generate the precise symbolic matrix (rather than a numerical representation) from a \texttt{CircuitIO} object. The symbolic matrices can be used for the analysis tasks of quantum circuits. For example, the precise equivalence checking for two quantum circuits.


\subsubsection{Hamiltonian evolution}
For quantum simulation workloads, PyQuantumKit provides a type to represent a
Hermitian operator $H = \sum_k c_k P_k$ as a sum of $n$-qubit Pauli strings
$P_k \in \{I,X,Y,Z\}^{\otimes n}$ with real coefficients $c_k$. It also provides a primitive synthesizes $\exp(-\mathrm{i} P_k \tau)$ under the
standard rotation convention $R_P(\theta) = \exp(-\mathrm{i}\theta P / 2)$.
The weight of a Pauli string is its number of non-identity tensor factors. For
example, $X\otimes I\otimes I$ and $X\otimes Y\otimes Z$ have weights one and
three, respectively. If the weight is one or two, the corresponding one- or
two-qubit rotation $R_P(2\tau)$ is emitted directly. For a higher-weight string,
single-qubit basis changes convert every non-identity factor to $Z$. A CNOT
ladder then accumulates the parity of these qubits onto one target qubit, on
which $R_Z(2\tau)$ is applied. Reversing the CNOT ladder and basis changes
completes the implementation of $\exp(-\mathrm{i} P_k \tau)$. Time
evolution over duration $t$ in $n$ steps is generated via either the
first-order Lie--Trotter product formula \cite{Lloyd1996},
\begin{equation}
  U_1(t; n) = \left(\prod_k \exp(-\mathrm{i} c_k \delta t\, P_k)\right)^n,
  \qquad \delta t = \frac{t}{n},
  \label{eq:trotter}
\end{equation}
or the second-order symmetric Suzuki--Trotter formula \cite{Suzuki1991}:
\begin{equation}
  U_1(t; n) = \left( \prod_{k\uparrow} \exp(-\mathrm{i} c_k \delta t\, P_k)\right)^n \left( \prod_{k\downarrow} \exp(-\mathrm{i} c_k \delta t\, P_k)\right)^n ,
  \qquad \delta t = \frac{t}{2n},
  \label{eq:trotter2}
\end{equation}






\section{Unified execution and cloud QPU measurement result normalization}
\label{sec:execution}
To show the unified execution model of PyQuantumKit software stack,
Listing~\ref{lst:ghz} illustrates a backend-independent GHZ circuit construction and execution example.
A circuit or typed program is written using only \pqk{} abstractions and passed to \texttt{run()} from \texttt{pqk\_run}. Execution options passed explicitly in Python take precedence over command-line flags, otherwise, \texttt{pqk\_run} parses \texttt{-provider}, \texttt{-backend}, \texttt{-shots} and \texttt{-api-key-file} so that user-defined physics parameters coexist cleanly on the same command line. Switching from a local statevector simulator to a superconducting, photonic, trapped-ion or neutral-atom cloud QPU therefore requires zero edits to the Python source code.

Listing~\ref{lst:qasm} shows the standalone OpenQASM~2.0 \cite{Cross2017}
code generated by \path{CircuitIO.export_standalone_code} for three-qubit GHZ
state preparation. Because every backend consumes translations derived from a single
\texttt{CircuitIO} instance, manual target-by-target circuit maintenance is eliminated.
All simulator and hardware executions in this example originate from
shared \texttt{CircuitIO} definitions rather than hand-maintained per-backend source code.

\begin{lstlisting}[style=py,caption={Backend-independent GHZ circuit construction and execution. Switching between local simulators and heterogeneous cloud QPUs requires only command-line flags (e.g., \texttt{-provider quafu -backend Haituo -shots 1024}).},label={lst:ghz}]
import pyquantumkit as pqk
from pqk_run import run

def ghz(circuit, n):
    pqk.apply_gate(circuit, "H", [0])
    for qubit in range(1, n):
        pqk.apply_gate(circuit, "CX", [0, qubit])
    pqk.apply_measure(circuit, range(n), range(n))

circuit = pqk.CircuitIO(3, 3)
ghz(circuit, 3)
result = run(circuit)
print(result.provider, result.backend, result.protocol, result.counts)
\end{lstlisting}

\begin{lstlisting}[style=plain,caption={Standalone OpenQASM~2.0 code for three-qubit GHZ state preparation.},label={lst:qasm}]
// OpenQASM 2.0 code exported from PyQuantumKit
OPENQASM 2.0;
include "qelib1.inc";
qreg ghz_q[3]; creg ghz_c[3];
h ghz_q[0];
cx ghz_q[0],ghz_q[1];
cx ghz_q[0],ghz_q[2];
measure ghz_q[0] -> ghz_c[0];
measure ghz_q[1] -> ghz_c[1];
measure ghz_q[2] -> ghz_c[2];
\end{lstlisting}

Six execution providers are integrated: \texttt{qiskit}, \texttt{originq}, \texttt{quafu}, \texttt{tianyan}, \texttt{openquantum} and \texttt{wuyue}. Table~\ref{tab:providers} summarizes their lowering paths, local simulator backends, cloud services and active bit-order protocols. For the four cloud providers with interfaces for querying available quantum processors (\texttt{originq}, \texttt{quafu}, \texttt{tianyan} and \texttt{openquantum}), \texttt{pqk\_run} queries the current device list before constructing a job, separating online QPUs from remote simulators and raising an immediate, informative error listing available targets if the requested backend is offline or misspelled. For \texttt{wuyue}, whose public SDK exposes submission and polling interfaces without a catalog query, device identifiers are validated upon submission and server rejections are translated into uniform \texttt{RunError} diagnostics. Across all providers, authentication failures are distinguished explicitly from device-selection, compilation and queue timeouts.

\begin{figure}[t]
\centering
\includegraphics[width=\linewidth]{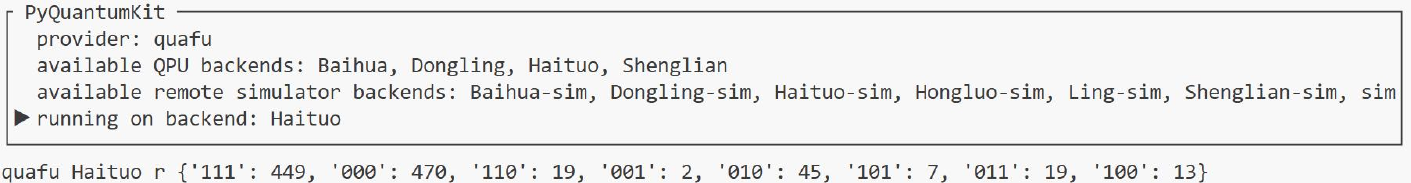}
\caption{Example output of code in Listing~\ref{lst:ghz} on the Quafu Haituo processor.
The display lists available QPU and simulator backends, identifies the selected
QPU, and reports the right-indexed bit-order protocol (\texttt{r}) and
the returned count results.}
\label{fig:quafuoutput}
\end{figure}

Figure~\ref{fig:quafuoutput} illustrates the runtime information returned by Listing~\ref{lst:ghz} on Quafu. Before execution, the interface distinguishes available physical processors from remote simulators. After execution, it reports the provider, selected backend, bit-order protocol and raw measurement counts.

\begin{table}[t]
\caption{Execution providers, lowering pathways and normalized result protocols
in \texttt{pqk\_run}. Local \texttt{quafu} lowers to \texttt{pyquafu} (protocol
\texttt{l}), whereas Quafu cloud submits OpenQASM~2.0 through
\texttt{quafu-sdk} whose default \texttt{qiskit} server compiler returns
protocol \texttt{r}. TianYan maps QCIS onto the target chip coupling graph via
\texttt{cqlib} before submission.}
\label{tab:providers}
\begin{tabular*}{\tblwidth}{@{\extracolsep{\fill}}lllll@{}}
\toprule
Provider & Lowered representation & Local simulator & Cloud service & Cloud protocol \\
\midrule
\texttt{qiskit} & Qiskit \texttt{QuantumCircuit} & \texttt{AerSimulator} (\texttt{l}) & --- & --- \\
\texttt{originq} & \texttt{pyqpanda3} & \texttt{CPUQVM} & OriginQ QCloud & \texttt{r} \\
\texttt{quafu} & \texttt{pyquafu} / OpenQASM~2.0 & \texttt{quafu.simulate} (\texttt{l}) & BAQIS Quafu (\texttt{quafu-sdk}) & \texttt{r} \\
\texttt{tianyan} & \texttt{cqlib} (QCIS) & \texttt{StatevectorSimulator} & China Telecom TianYan & \texttt{l} \\
\texttt{wuyue} & Qiskit \texttt{QuantumCircuit} & Full-amplitude simulator & China Mobile WuYue & \texttt{r} \\
\texttt{openquantum} & OpenQASM~2.0 & --- & Open Quantum & \texttt{r} \\
\bottomrule
\end{tabular*}
\end{table}

A critical contribution of \texttt{pqk\_run} revealed during multi-cloud integration is normalizing substantial differences in measurement result formats behind a unified \texttt{RunResult(counts, provider, backend, task\_id, protocol, interpreted)} object:

\begin{enumerate}
  \item \textbf{Intra-provider endianness shifts:}
  On Quafu, local simulation via \texttt{pyquafu} returns left-indexed strings (\texttt{protocol="l"}), whereas cloud submission via \texttt{quafu-sdk} defaults to a server-side \texttt{qiskit} compiler returning right-indexed strings (\texttt{protocol="r"}). \texttt{pqk\_run} inspects the active compiler configuration and records the matching protocol automatically.
  
  \item \textbf{Probability versus shot-histogram payloads:}
  OriginQ QCloud returns normalized floating-point probabilities rather than integer counts, while TianYan returns either shot-by-shot bit arrays or little-endian probability maps. \texttt{pqk\_run} rescales probabilities to integer counts rounded at the requested shot budget and maps partial measurements onto their declared classical-bit indices.
  
  \item \textbf{Hardware-specific key and register encodings:}
  Even within a single aggregator (\texttt{wuyue}), sub-vendor QPUs return divergent formats: \texttt{Matrix2} encodes outcomes as zero-padded decimal strings, \texttt{Qz-01-Surface} and \texttt{Mq-02} return full-chip bit strings (one bit per physical qubit on the 17- or 24-qubit processor, with the measured classical bits occupying the trailing \texttt{ncbits} positions), and \texttt{Mq-02} leaves the primary count dictionary empty while storing histograms inside a raw JSON \texttt{lineResult} payload. \texttt{pqk\_run} detects and normalizes all of these cases into fixed-width \texttt{ncbits} binary strings before invoking \texttt{QProgramBuilder.interpret\_result\_dict} when running typed programs.
\end{enumerate}

\section{Evaluation and applications}
\label{sec:applications}

Our evaluation is designed to test three core hypotheses: (i)~translations
generated from \texttt{CircuitIO} preserve exact unitary and sampling semantics
across distinct SDKs; (ii)~protocol-tagged result normalization and
\texttt{QProgramBuilder} decoding preserve domain-level observables across
opposite bit-order conventions and heterogeneous cloud schemas; and (iii)~a
single unmodified Python source program enables controlled, reproducible
experimental comparisons across diverse quantum hardware architectures. Exact
reference expectations are computed from dense matrix exponentials or noiseless
statevector simulators derived from the identical \texttt{CircuitIO} objects. We first
present the 13-processor cross-architecture hardware evaluation
(Section~\ref{sec:hardware}), followed by multi-QPU
application studies covering
quantum kernel estimation (Section~\ref{sec:kernel}), 
transverse-field Ising model Trotter evolution (Section~\ref{sec:ising}), 
$\mathbb{Z}_2$ lattice gauge theory (Section~\ref{sec:z2}) 
and quantum unsigned integers (Section~\ref{sec:quint}).

\subsection{Cross-architecture hardware evaluation across various quantum processors}
\label{sec:hardware}

To evaluate source-level portability across heterogeneous physical platforms, we
surveyed all publicly accessible quantum processors listed as online during the
evaluation across five cloud services: Origin Quantum \cite{OriginQCloud}
(usage-based access / commercial), BAQIS Quafu \cite{QuafuCloud} (open access), China
Telecom TianYan \cite{TianYanCloud} (open access), China Mobile WuYue
\cite{WuYueCloud} (open access), and Open Quantum \cite{openquantum} (quota-based aggregator).
Offline quantum processors and cloud simulators were excluded.
Table~\ref{tab:calib} catalogs all 14 online QPUs identified across
the five services, spanning four distinct physical qubit architectures:
9 superconducting processors, one photonic processor (\texttt{PQPUMESH8}),
three trapped-ion processors (\texttt{aqt:ibex-q1},
\texttt{Qudoor-Q100}, \texttt{Matrix2}) and one neutral-atom processor
(\texttt{Hanyuan-01}), with device sizes ranging from $3$ to $180$ qubits and
published relaxation lifetimes $T_1$ spanning tens of microseconds on
superconducting chips to seconds and hours on atomic platforms.

The provider-independent \pqk{} programs were executed
across the catalog without modifying a single line of circuit code,
varying only the CLI flags \texttt{-provider}, \texttt{-backend},
\texttt{-shots} and \texttt{-api-key-file}:
\begin{enumerate}
  \item \textbf{Bit-order calibration:} applies a
  single Pauli-$X$ gate to qubit~$0$ of a three-qubit register $\ket{000}$,
  preparing logical $\ket{1}_0\ket{0}_1\ket{0}_2$, which must appear as
  \texttt{001} under protocol \texttt{r} and \texttt{100} under protocol
  \texttt{l}.
  \item \textbf{Multipartite entanglement:} prepares the
  $n$-qubit Greenberger--Horne--Zeilinger (GHZ) state for $n=3$,
  \begin{equation}
    \ket{\mathrm{GHZ}_n}
    = \frac{1}{\sqrt{2}}\left(\ket{0}^{\otimes n}+\ket{1}^{\otimes n}\right),
    \label{eq:ghz}
  \end{equation}
  via $H$ on qubit~$0$ followed by $\mathrm{CX}_{0,1}$ and $\mathrm{CX}_{0,2}$,
  measuring the fraction of shots in the two GHZ computational-basis outcomes,
  $P(000)+P(111)$, which quantifies confinement to the target subspace without
  probing coherence.
  \item \textbf{Hamiltonian evolution:} evolves $\ket{0}^{\otimes N}$
  under the one-dimensional open-boundary transverse-field Ising model (TFIM)
  \cite{Pfeuty1970},
  \begin{equation}
    H = -J\sum_{i=0}^{N-2} Z_i Z_{i+1} - h\sum_{i=0}^{N-1} X_i,
    \label{eq:ising}
  \end{equation}
  for $N=3$, $J=h=1$ and $t=0.5$ using one first-order Lie--Trotter step
  \eqref{eq:trotter}, and measures the site-averaged longitudinal magnetization
  \begin{equation}
    m_z(t) = \frac{1}{N}\sum_{i=0}^{N-1}\langle Z_i\rangle.
    \label{eq:mz}
  \end{equation}
\end{enumerate}

Each job requested $N_{\mathrm{shots}}=1024$ repetitions, except on
\texttt{Matrix2}, where the platform limits each job to $1000$ shots.
Table~\ref{tab:calib} compiles the device calibration data published by
each provider at job submission time. The symbols $F_1$, $F_2$ and
$F_{\mathrm{ro}}$ denote single-qubit gate fidelity, two-qubit gate fidelity and
readout-assignment fidelity, respectively. Except for the five WuYue processors
(whose console reports chip-wide arithmetic averages without readout figures),
their values are medians over available per-qubit or per-coupler records.
Quafu readout averages the $\ket{0}$ and $\ket{1}$ assignment fidelities in the active layer,
TianYan's percentage gate errors are converted to $1 - \epsilon$, and Open Quantum values aggregate
published randomized-benchmarking and calibration records. Physical $T_1$ meanings also differ by
qubit encoding: \texttt{aqt:ibex-q1} encodes optical $^{40}\mathrm{Ca}^{+}$
qubits limited by the $\sim 1.1\text{--}1.2~\mathrm{s}$ radiative lifetime of
the metastable $3D_{5/2}$ state, whereas \texttt{Matrix2} and
\texttt{Qudoor-Q100} employ hyperfine clock states with lifetimes around
$100~\mathrm{s}$ to $24~\mathrm{h}$,
and \texttt{PQPUMESH8} is governed by optical loss rather than energy-level relaxation.
Because benchmarking protocols and subset coverage vary substantially across
vendors---for example, \texttt{WK\_C180\_2} publishes single-qubit
characterization records for only 17 of its 180 qubits and two-qubit records
for 40 couplers---Table~\ref{tab:calib} provides contextual device metadata
rather than a directly comparable ranking of processor performance.

\begin{table}[t]
\caption{Catalog of the 14 online cloud quantum processors surveyed at
submission time across five providers and four hardware architectures. $F_1$,
$F_2$ and $F_{\mathrm{ro}}$ denote single-qubit gate, two-qubit gate and
readout-assignment fidelities, respectively. Except for the five WuYue rows
(provider-reported chip averages) and chip-wide values on \texttt{ibex-q1},
their values are medians of published records.
($^{\dagger}$OriginQ's unified API schema populates the \texttt{PQPUMESH8} $T_1$
field with $17.5~\mu\mathrm{s}$, which does not represent a
relaxation lifetime; $^{\ddagger}$reported by the provider.)}
\label{tab:calib}
\begin{tabular*}{\tblwidth}{@{\extracolsep{\fill}}lllrrrrr@{}}
\toprule
Provider & Architecture & Backend & Qubits & $F_1$ & $F_2$ & $F_{\mathrm{ro}}$ & $T_1$ \\
\midrule
OriginQ & Photonic        & PQPUMESH8   &   3 & 0.9985 & 0.9593 & 0.8972 & ---$^{\dagger}$ \\
OriginQ & Superconducting & WK\_C180    & 180 & 0.9988 & 0.9793 & 0.9280 & $33.8~\mu\mathrm{s}$ \\
OriginQ & Superconducting & WK\_C180\_2 & 180 & 0.9992 & 0.9887 & 0.9404 & $38.1~\mu\mathrm{s}$ \\
Quafu   & Superconducting & Baihua      & 156 & 0.9990 & 0.9840 & 0.9507 & $70.6~\mu\mathrm{s}$ \\
Quafu   & Superconducting & Haituo      &  84 & 0.9980 & 0.9870 & ---    & $77.0~\mu\mathrm{s}$ \\
Quafu   & Superconducting & Shenglian   &  84 & 0.9990 & 0.9745 & 0.8130 & $40.0~\mu\mathrm{s}$ \\
TianYan & Superconducting & tianyan176  &  66 & 0.9988 & 0.9887 & 0.9620 & $28.1~\mu\mathrm{s}$ \\
WuYue & Superconducting & Qz-01-Surface &  17 & 0.99923 & 0.99433 & --- & $35.5~\mu\mathrm{s}$ \\
WuYue & Superconducting & Mq-02         &  24 & 0.99943 & 0.99569 & --- & $60.2~\mu\mathrm{s}$ \\
WuYue & Trapped ion     & Qudoor-Q100   &  20 & 0.980   & 0.950   & --- & $24~\mathrm{h}^{\ddagger}$ \\
WuYue & Trapped ion     & Matrix2       &   5 & 0.999   & 0.980   & --- & $100~\mathrm{s}^{\ddagger}$ \\
WuYue & Neutral atom    & Hanyuan-01    & 100 & 0.99977 & 0.900   & --- & $1.4~\mathrm{s}$ \\
OpenQuantum & Trapped ion     & aqt:ibex-q1 &  12 & 0.9998 & 0.9800 & 0.9978 & $1.12~\mathrm{s}$ \\
OpenQuantum & Superconducting & rigetti:cepheus-1-108q & 108 & 0.9983 & 0.9873 & 0.9680 & $27.3~\mu\mathrm{s}$ \\
\bottomrule
\end{tabular*}
\end{table}

For the one-step $N=3$ TFIM circuit at $t=0.5$, \texttt{pqk\_hsim\_paulis\_trotter}
emits two $R_{ZZ}(-1)$ gates followed by three $R_X(-1)$ gates. Because the
initial state $\ket{000}$ is an eigenstate of every $Z_i Z_{i+1}$ operator, the
first-order $ZZ$ layer acts only as a global phase, and the subsequent
transverse-field rotations prepare $\big(R_X(-1)\ket{0}\big)^{\otimes 3}$.
With $R_X(\theta)=e^{-\mathrm{i}\theta X/2}$,
$R_X(-1)\ket{0}=\cos(1/2)\ket{0}+\mathrm{i}\sin(1/2)\ket{1}$, giving
$\langle Z_i\rangle=\cos^2(1/2)-\sin^2(1/2)=\cos 1\approx0.540$ on every site.
The exact continuous-time evolution $\exp(-\mathrm{i}Ht)\ket{000}$ instead
yields $m_z=0.6033$ because the $ZZ$ and $X$ terms do not commute, so the
one-step circuit is only a Trotter approximation to $\exp(-\mathrm{i}Ht)$. Comparing hardware outputs against the exact unitary of
the submitted circuit cleanly separates physical hardware and
backend-compilation error from analytical Trotter discretization error, while
still exercising two-qubit entangling gates on every QPU because hardware
compilers execute the physical $R_{ZZ}$ decompositions prior to the $R_X$
layer. All backends received translations of the identical \texttt{CircuitIO}
definition: OriginQ, WuYue and Open Quantum consumed the generated circuit via
their respective \texttt{pyqpanda3}, Qiskit and OpenQASM~2.0 pathways,
TianYan lowered \texttt{CX} to \texttt{H}--\texttt{CZ}--\texttt{H} and $R_{ZZ}$
to \texttt{CX}--\texttt{RZ}--\texttt{CX} in QCIS, and Quafu used the same
unitary-equivalent \texttt{CX}--\texttt{RZ}--\texttt{CX} substitution.

The calibration runs directly validate \pqk{}'s endianness metadata across
all cloud stacks. OriginQ, Quafu, Open Quantum and WuYue returned
\texttt{protocol="r"} (target \texttt{001}), whereas TianYan returned
\texttt{protocol="l"} (target \texttt{100}). As shown by $P_{\mathrm{cal}}$ in
Table~\ref{tab:ghzhw}, 13 of the 14 processors completing calibration
concentrated $87.6\%$--$100.0\%$ of shots in the expected bit string. The sole outlier,
\texttt{rigetti:cepheus-1-108q}, returned \texttt{001} in $419$ shots and
\texttt{011} in $536$ shots. Under \texttt{protocol="r"}, qubit~$0$ is the
rightmost character, so the outcomes ending in $1$ give the marginal probability
$P(q_0=1)=(419+536+11+18)/1024\approx0.961$, where the four terms are
the counts of \texttt{001}, \texttt{011}, \texttt{101} and \texttt{111},
respectively. The reversed string \texttt{100} occurred in $0$ of $1024$ shots,
supporting the protocol assignment.

\begin{table}[t]
  \caption{Cloud measurement outcomes across surveyed processors ($1024$
  requested shots per circuit except \texttt{Matrix2} at $1000$). $P_{\mathrm{cal}}$ is the measured frequency
  of the expected calibration string (\texttt{001} under protocol \texttt{r};
  \texttt{100} under protocol \texttt{l}). ``GHZ'' denotes
  $P(000)+P(111)$, and the one-step TFIM reference is the exact circuit value
  $\cos 1 \approx 0.540$. Dashes indicate jobs declined because of account quotas.}
  \label{tab:ghzhw}
  \begin{tabular*}{\tblwidth}{@{\extracolsep{\fill}}lccccc@{}}
  \toprule
  Backend & $P_{\mathrm{cal}}$ & $P(000)$ & $P(111)$ & GHZ & $m_z$ \\
  \midrule
  Ideal          & 1.000 & 0.500 & 0.500 & 1.000 & 0.540 \\
  PQPUMESH8      & 0.998 & 0.485 & 0.513 & 0.998 & 0.535 \\
  WK\_C180       & 0.955 & 0.455 & 0.508 & 0.963 & 0.443 \\
  WK\_C180\_2    & 0.977 & 0.478 & 0.478 & 0.955 & 0.513 \\
  Baihua         & 0.961 & 0.472 & 0.366 & 0.838 & 0.511 \\
  Haituo         & 0.876 & 0.216 & 0.420 & 0.636 & 0.238 \\
  Shenglian      & 0.888 & 0.408 & 0.374 & 0.782 & 0.135 \\
  tianyan176     & 0.932 & 0.381 & 0.400 & 0.781 & 0.604 \\
  aqt:ibex-q1 & 0.994 & ---   & ---   & ---   & ---   \\
  rigetti:cepheus-1-108q & 0.409 & 0.391 & 0.249 & 0.640 & 0.464 \\
  Qz-01-Surface  & 0.978 & 0.491 & 0.470 & 0.961 & 0.588 \\
  Mq-02          & 0.978 & 0.510 & 0.417 & 0.927 & 0.404 \\
  Qudoor-Q100    & 1.000 & 0.468 & 0.532 & 1.000 & 0.533 \\
  Matrix2        & 0.996 & 0.461 & 0.527 & 0.988 & 0.548 \\
  Hanyuan-01     & 0.990 & 0.457 & 0.463 & 0.920 & 0.482 \\
  \bottomrule
  \end{tabular*}
  \end{table}

\begin{figure}[!htbp]
  \centering
  \includegraphics[width=\linewidth]{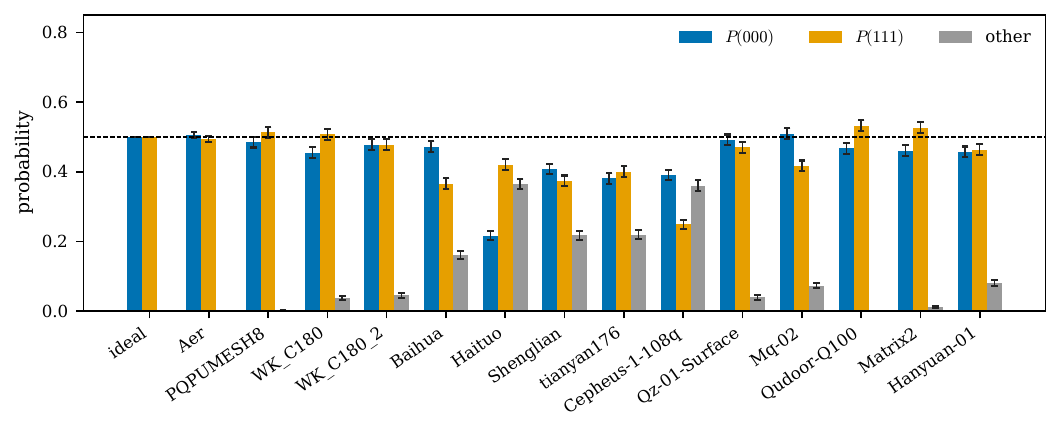}
  \caption{Three-qubit GHZ measurement probabilities across the 13 physical
  quantum processors completing all benchmark circuits, alongside the analytical
  ideal distribution and local Qiskit \texttt{AerSimulator} ($4096$ shots). Error
  bars denote $\pm 1\sigma$ standard errors of $N_\mathrm{shots}$ sampling, and the dashed line marks $1/2$.}
  \label{fig:ghzhw}
  \end{figure}

\begin{figure}[!htbp]
  \centering
  \includegraphics[width=\linewidth]{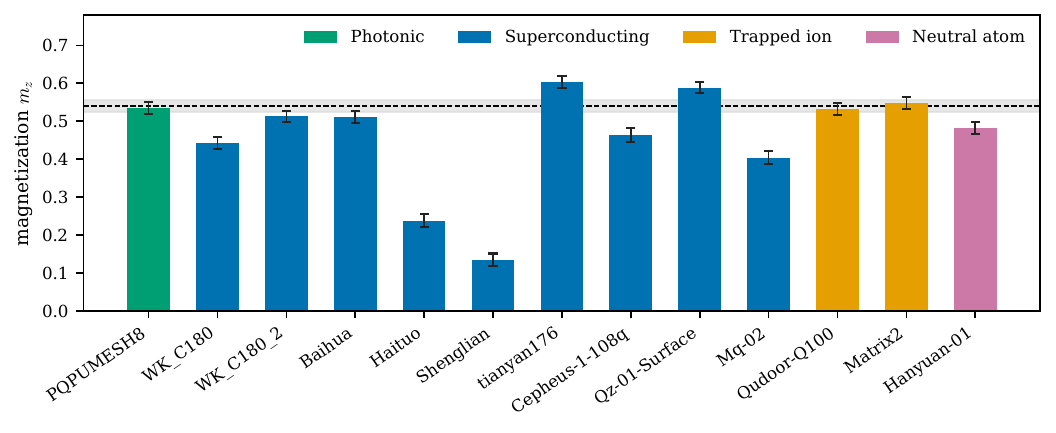}
  \caption{One-step transverse-field Ising model magnetization $m_z$ ($N=3, J=h=1,
  t=0.5$) executed from the identical \pqk{} circuit across four
  quantum hardware architectures (color-coded). Error bars show $\pm 1\sigma$
  standard errors of the mean computed directly from the $N_\mathrm{shots}$ sampling of multi-qubit results.
  The dashed line and gray band indicate the ideal circuit value $\cos 1$ and its ideal uncorrelated $1024$-shot standard error.}
  \label{fig:isinghw}
  \end{figure}

Table~\ref{tab:ghzhw} and Figures~\ref{fig:ghzhw}--\ref{fig:isinghw} present
the experimental outcomes across the 13 processors that completed all three
circuits (\texttt{aqt:ibex-q1} completed calibration
($1018/1024$ shots in \texttt{001}), whereas its entangling jobs were declined
due to public-plan credit quotas).
At $N_{\mathrm{shots}}=1024$, finite-shot sampling introduces binomial
uncertainty. For a bit string with true occurrence probability $p$, the standard
error of its measured frequency is
\begin{equation}
  \sigma_p=\sqrt{\frac{p(1-p)}{N_{\mathrm{shots}}}}
  \leq \sqrt{\frac{0.25}{1024}}\approx0.0156,
\end{equation}
where the maximum occurs at $p=1/2$.
On the other hand, as mentioned in the above $N=3$ TFIM circuit, for the ideal product state,
let $z_i\in\{+1,-1\}$ denote the random outcome of a single measurement of the
Pauli operator $Z_i$, with $\mathbb{E}[z_i]=\langle Z_i\rangle=\cos1$. Then
$\operatorname{Var}(z_i)=\mathbb{E}[z_i^2]-\mathbb{E}[z_i]^2=1-\cos^2 1$.
Because the three qubits are independent in this reference model, the per-shot
magnetization $m_z^{(\mathrm{shot})}=(z_0+z_1+z_2)/3$ has variance
\begin{equation}
  \operatorname{Var}(m_z^{(\mathrm{shot})})
  =\frac{1}{3^2}\left[\operatorname{Var}(z_0)+\operatorname{Var}(z_1)
  +\operatorname{Var}(z_2)\right]
  =\frac{1-\cos^2 1}{3}.
\end{equation}
The sample mean over $N_{\mathrm{shots}}=1024$ independent shots therefore has standard error
\begin{equation}
  \sigma_{m_z}^{\mathrm{ideal}}
  =\sqrt{\frac{\operatorname{Var}(m_z^{(\mathrm{shot})})}{N_{\mathrm{shots}}}}
  =\sqrt{\frac{1-\cos^2 1}{3\times1024}}
  \approx0.015.
\end{equation}

  \begin{table}[t]
  \caption{Site-resolved longitudinal expectations $\langle Z_i\rangle$ and mean
  magnetization $m_z$ for the $N=3$ one-step transverse-field Ising model across all 13 completed
  QPUs.}
  \label{tab:isinghw}
  \begin{tabular*}{\tblwidth}{@{\extracolsep{\fill}}lccccc@{}}
  \toprule
  Backend & Shots & $\langle Z_0\rangle$ & $\langle Z_1\rangle$ & $\langle Z_2\rangle$ & $m_z$ \\
  \midrule
  Circuit (ideal) & --- & 0.540 & 0.540 &  0.540 & 0.540 \\
  PQPUMESH8    & 1024 & 0.543 & 0.520 &  0.543 & 0.535 \\
  WK\_C180     & 1024 & 0.732 & 0.450 &  0.147 & 0.443 \\
  WK\_C180\_2  & 1024 & 0.481 & 0.545 &  0.512 & 0.513 \\
  Baihua       & 1024 & 0.512 & 0.570 &  0.451 & 0.511 \\
  Haituo       & 1024 & 0.518 & 0.438 & $-0.240$ & 0.238 \\
  Shenglian    & 1024 & 0.330 & $-0.342$ &  0.416 & 0.135 \\
  tianyan176   & 1024 & 0.531 &  0.557 &  0.723 & 0.604 \\
  cepheus-1-108q & 1024 & 0.492 &  0.316 &  0.584 & 0.464 \\
  Qz-01-Surface & 1024 & 0.561 & 0.541 &  0.662 & 0.588 \\
  Mq-02         & 1024 & 0.533 & 0.586 &  0.094 & 0.404 \\
  Qudoor-Q100   & 1024 & 0.545 & 0.547 &  0.508 & 0.533 \\
  Matrix2       & 1000 & 0.514 & 0.592 &  0.538 & 0.548 \\
  Hanyuan-01    & 1024 & 0.547 & 0.418 &  0.480 & 0.482 \\
  \bottomrule
  \end{tabular*}
  \end{table}

The shaded band in Figure~\ref{fig:isinghw} denotes the ideal
standard error around the expectation value $\cos1$, rather than a model of device noise.
The main results are summarized as follows:

\begin{itemize}
  \item \textbf{Variation across hardware architectures under a common program source.}
  The GHZ computational-basis population $P(000)+P(111)$ (which bounds state
  preparation and readout confinement in the computational basis without
  measuring off-diagonal parity coherence) spans $0.636$ on \texttt{Haituo} and
  $0.640$ on \texttt{cepheus-1-108q} up to $0.998$ on photonic
  \texttt{PQPUMESH8} and $1.000$ on trapped-ion \texttt{Qudoor-Q100}. Similarly,
  the one-step TFIM magnetization spans $0.135$ (\texttt{Shenglian}) to $0.604$
  (\texttt{tianyan176}) around the ideal circuit reference $0.540$.
  Representatives of the photonic and trapped-ion architectures---photonic
  \texttt{PQPUMESH8} ($0.535 \pm 0.015$) and trapped-ion \texttt{Qudoor-Q100}
  ($0.533 \pm 0.015$) and \texttt{Matrix2} ($0.548 \pm 0.015$)---agree with
  the ideal circuit expectation within errors.

  \item \textbf{Qubit-resolved outcomes reveal deviations hidden by the mean
  magnetization.} Table~\ref{tab:isinghw} shows the value of retaining
  qubit-resolved expectations through \pqk{}'s ordered decoding.
  \texttt{PQPUMESH8} yields nearly identical expectations $(0.543,0.520,0.543)$,
  whereas \texttt{WK\_C180} shows pronounced qubit-to-qubit variation
  $(0.732,0.450,0.147)$. \texttt{Mq-02} gives a much lower expectation on
  qubit~2 ($0.094$ versus $0.533$ and $0.586$), while \texttt{Haituo} and
  \texttt{Shenglian} produce negative single-qubit expectations ($-0.240$ and
  $-0.342$), in contrast to the positive ideal value. The mean magnetizations
  on \texttt{tianyan176} ($0.604$) and \texttt{Qz-01-Surface} ($0.588$) exceed
  $\cos1$ by $4.3$ and $3.3$ empirical standard errors, respectively.
  Their larger $\langle Z_2\rangle$ values at the endpoint of the logical
  register ($0.723$ and $0.662$) may reflect relaxation toward
  $\ket{0}$ or ground state readout bias, although these measurements cannot
  distinguish these mechanisms from other hardware or compilation effects.
\end{itemize}

\subsection{Quantum kernel estimation and circuit inversion}
\label{sec:kernel}

Quantum kernel estimation provides a functional test of parameterized circuit construction, composition and inversion.
A feature map $U(\mathbf{x})\ket{0}^{\otimes n}$ embeds a classical vector into a quantum state,
and the kernel between two samples is the return probability \cite{Havlicek2019}
\begin{equation}
  K(\mathbf{x},\mathbf{y})=\left|\bra{0}^{\otimes n}U(\mathbf{y})^{\dagger}
  U(\mathbf{x})\ket{0}^{\otimes n}\right|^2.
  \label{eq:kernel}
\end{equation}
For a set of samples $\{\mathbf{x}_i\}_{i=1}^{m}$, 
the ideal Gram matrix $G_{ij}=K(\mathbf{x}_i,\mathbf{x}_j)$ is symmetric and
positive semidefinite, with unit diagonal. 
Experimentally, the second feature map is constructed as a separate \texttt{CircuitIO} object
and inverted using \texttt{inverse()} before being appended to the first. 
This procedure tests whether the framework preserves the algebraic structure of the computation
rather than merely the forward translation of individual gates.

The test uses a two-qubit feature map with
$\mathbf{x}=(x^{(0)},x^{(1)})\in\mathbb{R}^2$.
On each qubit $i$, it applies $H$ followed by $U_1(2x^{(i)})$,
and then implements
$\mathrm{CX}_{0,1}\,U_1(\phi(\mathbf{x}))\,\mathrm{CX}_{0,1}$,
where $\phi(\mathbf{x})=2(\pi-x^{(0)})(\pi-x^{(1)})$ is fixed by the benchmark definition.
The CNOT pair computes and uncomputes the two-qubit parity around the phase gate, 
producing an entangling phase interaction.
Four manually selected samples,
$\mathbf{x}_1=(0.15,0.20)$, $\mathbf{x}_2=(0.25,0.10)$, $\mathbf{x}_3=(0.80,0.85)$ and $\mathbf{x}_4=(0.90,0.70)$, 
define two well-separated pairs. 
The resulting ideal Gram matrix has high within-pair entries and substantially smaller between-pair entries.
It serves as a structured, exactly calculable reference rather than as a classification result on an external dataset.

\begin{figure}[!htbp]
\centering
\includegraphics[width=\linewidth]{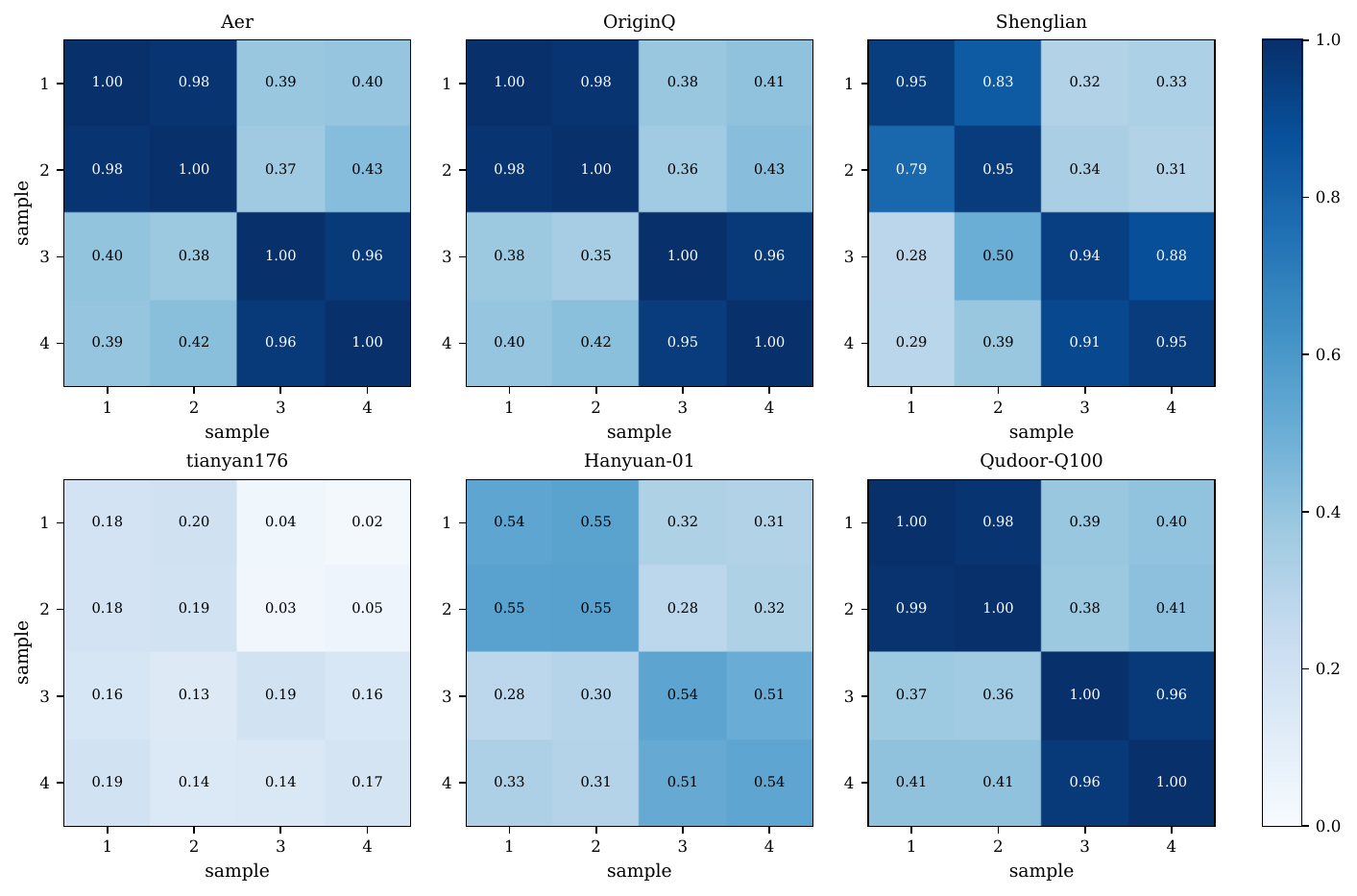}
\caption{Estimated quantum kernel Gram matrices from the same \pqk{}
source. Entry $(i,j)$ is the measured all-zero frequency after applying
$U(\mathbf{x}_i)$ followed by $U(\mathbf{x}_j)^\dagger$. Each ordered pair
was sampled with $4096$ shots on each local simulator and $1024$ shots on
each QPU.}
\label{fig:kernel}
\end{figure}

Figure~\ref{fig:kernel} compares the same source program on two local simulators ($4096$
shots) and four physical QPUs spanning three hardware architectures ($1024$ shots).
The local simulators reproduce the ideal Gram matrix structure and unit diagonals,
thereby validating the inverse construction.
Among the physical hardware results, the trapped-ion \texttt{Qudoor-Q100} remains close to this reference,
while Superconducting \texttt{Shenglian} retains clear block contrast with diagonals $0.94$--$0.95$.
Neutral-atom \texttt{Hanyuan-01} preserves the qualitative block structure but has diagonal
return probabilities of only $0.54$--$0.56$.
For superconducting \texttt{tianyan176}, these entries decrease to $0.17$ to $0.19$. 
The comparison thus exposes backend-dependent degradation under a fixed logical workload.
It should not be interpreted as an intrinsic device-wide performance limit,
because physical qubits mapping and native gate compilation remain backend dependent.

\subsection{Transverse-field Ising model and Trotter convergence}
\label{sec:ising}

The transverse-field Ising model provides a complementary test of multi-step Hamiltonian simulation
and qubit resolved decoding. We evolve the open boundary Hamiltonian in Eq.~\eqref{eq:ising} for $N=4$ spins with $J=h=1$,
starting from $\ket{\psi_0}=\ket{0}^{\otimes 4}$. 
In contrast to the single-step test of Section~\ref{sec:hardware}, 
repeated Trotter slices generate nontrivial noncommuting dynamics between $A = -J\sum_{i=0}^{N-2} Z_i Z_{i+1}$
and $B = -h\sum_{i=0}^{N-1} X_i$.

\begin{figure}[!htbp]
\centering
\includegraphics[width=\linewidth]{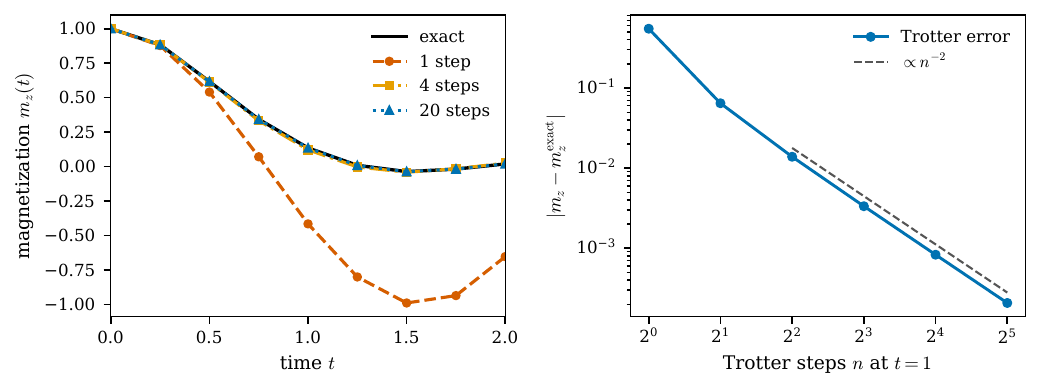}
\caption{Four-qubit open-boundary transverse-field Ising model ($J=h=1$,
initial state $\ket{0}^{\otimes 4}$). Left: longitudinal magnetization $m_z(t)$
comparing exact matrix exponentiation against first-order Trotter circuits with
$n=1,4,20$ steps. Right:
log--log convergence of $|m_z - m_z^{\mathrm{exact}}|$ at $t=1$ for
$n=1,2,4,8,16,32$, consistent with the asymptotic $n^{-2}$ scaling predicted by
Eq.~\eqref{eq:trotter_conj}. The dashed reference line is a guide to the eye
proportional to $n^{-2}$, not a fitting result.}
\label{fig:ising}
\end{figure}

Figure~\ref{fig:ising} compares exact matrix exponentiation
$\exp(-\mathrm{i}Ht)\ket{0}^{\otimes 4}$ with ideal statevectors of the noiseless circuits synthesized by \texttt{pqk\_hsim\_paulis\_trotter}.
At $t=1$, one Trotter step gives $m_z = -0.4161$,
which differs qualitatively from the exact value $0.1351$.
Increasing the number of steps to $n=4$ and 20 gives $0.1212$ and $0.1345$, respectively.
For $n\ge4$, successive reductions of $\delta t=t/n$ by a factor of two reduce the magnetization error by approximately a factor of four, 
establishing the asymptotic $O(n^{-2})$ convergence shown in the Figure~\ref{fig:ising}. 
The comparison uses the exact unitary of the generated circuit as well as the continuous time reference,
thereby separating implementation errors from Trotter discretization error.

Let's define 
$S_2(\delta t)=e^{-i\delta tA/2} e^{-i\delta tB} e^{-i\delta tA/2}$,
then the first-order circuit satisfies
\begin{equation}
  U_1(t;n)=\left(e^{-i\delta tB} e^{-i\delta tA}\right)^n
  =e^{i\delta tA/2}\big(S_2(\delta t)\big)^n e^{-i\delta tA/2}.
  \label{eq:trotter_conj}
\end{equation}
Because $\ket{\psi_0}$ is an eigenstate of $A$, 
the rightmost factor contributes only a global phase,
and the leftmost factor commutes with every measured $Z_i$.
Consequently, $U_1(t;n)$ and $S_2(\delta t)^n$ give identical longitudinal
magnetizations for this initial state, and $m_z$ inherits the
second-order error of the symmetric product despite the first-order implementation.
This cancellation is not generic and should not be assumed for other observables, such
as the transverse-field contribution to the energy.

We next examine the four-step reference circuit, which contain 12 logical $R_{ZZ}$ rotations,
or 24 CNOTs after the standard $\mathrm{CX}$--$R_Z$--$\mathrm{CX}$ expansion.
The three local simulators give $m_z=0.1219$--$0.1308$ for $8192$ shots 
and reproduce the ideal site-resolved bulk-versus-edge pattern.
This profile is reflection symmetric, however, and therefore cannot independently validate bit-order decoding.
Section~\ref{sec:quint} introduces an asymmetric test for that purpose.
Hardware execution further distinguishes the two QPUs tested here.
Trapped-ion \texttt{Qudoor-Q100} gives $m_z=0.097$ and retains the qualitative site-resolved pattern,
with an absolute error of approximately $0.024$ relative to the ideal circuit.
Superconducting \texttt{Shenglian} instead gives $m_z=0.389$,
corresponding to an error of approximately $0.268$.
These differences characterize the compiled workload on the two backends 
and are not obscured by comparison with the continous time limit.

\subsection{$\mathbb{Z}_2$ lattice gauge theory: symbolic verification and portability}
\label{sec:z2}
We next consider a Hamiltonian simulation problem in which circuit synthesis,
physical symmetries and observable decoding can be tested simultaneously.
The 1+1-dimensional $\mathbb{Z}_2$ lattice gauge theory with staggered fermions is particularly suitable for this purpose.
It's matter and gauge degrees of freedom both have two-level local Hilbert spaces,
while it's Hamiltonian hopping terms generate noncommuting dynamics 
and it's Gauss operators provide exactly conserved reference quantities \cite{Charles2024}.
An open chain with an even number of $N_s$ matter sites contains $N_s-1$ gauge links
and therefore requires $2N_s-1$ qubits, with each link situated between adjacent matter sites.

By setting lattice spacing to unit, the Jordan-Wigner form of the Hamiltonian is
\begin{equation}
H=\frac{1}{2}\sum_{n=0}^{N_s-2}X_{\ell_{n,n+1}}-\frac{m_0}{2}\sum_{n=0}^{N_s-1}(-1)^n Z_n+\frac{\eta}{4}\sum_{n=0}^{N_s-2}\bigl(X_n X_{n+1}+Y_n Y_{n+1}\bigr)Z_{\ell_{n,n+1}}.
\label{eq:z2ham}
\end{equation}
To construct a symmetric Trotter step of size $\epsilon$,
we collect the first two terms (electric and mass terms) in $H_1$
and the even and odd sites hopping terms in $H_2$ and $H_3$, respectively.
The terms within each group commute mutually,
and \path{pqk_hsim_paulis_suzuki2} implements
\begin{equation}
e^{-i\epsilon H_1/2}\,
e^{-i\epsilon H_2/2}\,
e^{-i\epsilon H_3}\,
e^{-i\epsilon H_2/2}\,
e^{-i\epsilon H_1/2}.
\label{eq:z2trotter}
\end{equation}
The logical register alternates matter sites and gauge links, $p_0,\ell_{01},e_1,\ell_{12},\ldots,e_{N_s-1}$.
Electric and mass terms reduce to $R_X(\epsilon)$ and $R_Z\bigl(-m_0\epsilon(-1)^n\bigr)$, respectively,
whereas \path{apply_exp_pauli} synthesizes the hopping term Pauli strings.

Before hardware execution, symbolic circuit matrices provide an independent check of the circuits.
We transcribe the two three-qubit circuits $U_{\mathrm{fh},1}$ and $U_{\mathrm{fh},2}$
proposed as alternative realizations in \cite{Charles2024}, retaining $\eta$ and $\epsilon$ as symbolic parameters.
For one site, $H_{\mathrm{hop}}=(\eta/4)(X_nX_{n+1}+Y_nY_{n+1})Z_{\ell_{n,n+1}}$.
With the computational basis ordered as $\ket{q_2q_1q_0}$, where qubits 0 and 2 are the matter sites and qubit 1 is the gauge link,
and with $c=\cos(\epsilon\eta/2)$ and $s=\sin(\epsilon\eta/2)$,
the \pqk{} symbolic simplification yields
\begin{equation}
\resizebox{0.93\textwidth}{!}{$\displaystyle
U_{\mathrm{fh},1}=
\begin{pmatrix}
1&0&0&0&0&0&0&0\\
0&c&0&0&is&0&0&0\\
0&0&1&0&0&0&0&0\\
0&0&0&c&0&0&-is&0\\
0&is&0&0&c&0&0&0\\
0&0&0&0&0&1&0&0\\
0&0&0&-is&0&0&c&0\\
0&0&0&0&0&0&0&1
\end{pmatrix},\qquad
U_{\mathrm{fh},2}=
\begin{pmatrix}
1&0&0&0&0&0&0&0\\
0&c&0&0&-is&0&0&0\\
0&0&1&0&0&0&0&0\\
0&0&0&c&0&0&is&0\\
0&-is&0&0&c&0&0&0\\
0&0&0&0&0&1&0&0\\
0&0&0&is&0&0&c&0\\
0&0&0&0&0&0&0&1
\end{pmatrix}.
$}
\label{eq:ufh}
\end{equation}
The two matrices differ in four entries, with
$\|U_{\mathrm{fh},1}-U_{\mathrm{fh},2}\|_F = 4|\sin(\epsilon\eta/2)|$,
and therefore do not represent the same circuit at a generic step size.
By contrast,
$\|U_{\mathrm{fh},1}U_{\mathrm{fh},2}-I\|_F = 1.9\times10^{-15}$ at $\eta=1$ and $\epsilon=0.3$.
The transcribed circuits thus implement inverse operations rather than equivalent decompositions.
Direct comparison with the matrix exponential establishes
$U_{\mathrm{fh},2}=\exp(-i\epsilon H_{\mathrm{hop}})$
and $U_{\mathrm{fh},1}=\exp(+i\epsilon H_{\mathrm{hop}})$,
with residuals below $2\times10^{-15}$.
We then use the forward sign of $U_{\mathrm{fh},2}$ in Eq.~\eqref{eq:z2trotter}.
This example shows how symbolic verification can resolve an implementation ambiguity 
that would otherwise propagate to every subsequent hardware execution.

We then study the real-time evolution of a state obtained by superposing the noninteracting vacuum
$\ket{\Omega(N_s)}$ with $X_m Z_{\ell_{m,m+1}}X_{m+1}\ket{\Omega(N_s)}$, where $m=N_s/2-1$ is site index of the central gauge link,
and $\ket{\Omega(N_s)}$ is defined as
\begin{equation}
\ket{\Omega(N_s)}=
\Bigl(\bigotimes_{n\ \mathrm{even}}\ket{0}_n\Bigr)
\Bigl(\bigotimes_{n\ \mathrm{odd}}\ket{1}_n\Bigr)
\Bigl(\bigotimes_{\ell}\ket{+}_{\ell}\Bigr),
\label{eq:z2vacuum}
\end{equation}
and the initial state is
\begin{equation}
\ket{\phi(N_s)}=\frac{\ket{\Omega(N_s)}+\ket{P(N_s)}}{\sqrt2},
\label{eq:z2state}
\end{equation}
where $\ket{P(N_s)}=O\ket{\Omega(N_s)}$.
The observable $O$ used both in this construction and in the subsequent measurement is
\begin{equation}
O=X_m Z_{\ell_{m,m+1}}X_{m+1}.
\label{eq:z2corr}
\end{equation}
Because $O^2=I$, the operator $O$ exchanges the orthogonal states $\ket{\Omega(N_s)}$ and $\ket{P(N_s)}$.
Their normalized superposition is therefore an eigenstate of $O$ with eigenvalue $+1$.
Explicitly, for the initial state,
\[
\langle O\rangle=\bra{\phi(N_s)}O\ket{\phi(N_s)}
=\langle \phi(N_s) | \phi(N_s) \rangle=1.
\]
If $U_{\mathrm{Trotter}}(\epsilon)$ denotes the symmetric step in Eq.~\eqref{eq:z2trotter},
the ideal reference for the measured correlator is
\begin{equation}
\langle O\rangle_{\epsilon}=
\bra{\phi(N_s)}U_{\mathrm{Trotter}}^{\dagger}(\epsilon)\,
O\,U_{\mathrm{Trotter}}(\epsilon)\ket{\phi(N_s)}.
\label{eq:z2correxpect}
\end{equation}

On the other hand, gauge invariance supplies another independent test of the same circuits.
For the open chain, 
the Gauss operators follow from the $\mathbb{Z}_2$ Gauss law are
\begin{equation}
\begin{aligned}
G_0&=Z_0X_{\ell_{01}},\\
G_n&=(-1)^nX_{\ell_{n-1,n}}Z_nX_{\ell_{n,n+1}},
\qquad 1\le n\le N_s-2,\\
G_{N_s-1}&=-X_{\ell_{N_s-2,N_s-1}}Z_{N_s-1}.
\end{aligned}
\label{eq:z2gauss}
\end{equation}
These operators commute with $H$, 
and for $\ket{\Omega(N_s)}$, every gauge link is in $\ket{+}$, the +1 eigenstate of the corresponding operator $X_\ell$.
The staggered occupation pattern likewise makes each local matter state a +1 eigenstate of $(-1)^nZ_n$.
Hence $G_n\ket{\Omega(N_s)}=+\ket{\Omega(N_s)}$.
The same eigenvalue applies to $\ket{P(N_s)}=O\ket{\Omega(N_s)}$, because $O$ commutes with every $G_n$,
where the anticommutations associated with the central matter site and gauge link cancel pairwise.
Consequently, the initial state $\ket{\phi(N_s)}$ and its ideal evolution remain in the joint +1 eigenspace of all Gauss operators.
Applying a Hadamard gate to every gauge link before measurement enables all $G_n$ to be reconstructed from a single computational basis sampling,
each measurement shot therefore determines all $G_n$ simultaneously, allowing both their individual expectations and joint statistics,
such as the fraction of shots satisfying all constraints.

At the program level, high level objects (such as \texttt{GaugeLink}) encapsulate the physical degrees of freedom,
so that observables are decoded by physical label rather than by backend specific qubit position.
We set $m_0=\eta=1$ and $\epsilon=0.3$ throughout, and the study is deliberately restricted to a single Trotter step,
which tests circuit construction without considering error mitigation.
For $N_s=4$, direct matrix exponentiation gives $\langle O\rangle_{\epsilon}^{\mathrm{exact}}\approx 0.9340$,
compared with $\langle O\rangle_{\epsilon}\approx0.9356$ for the Trotter circuit.
Meanwhile, a 4096-shot qiskit Aer sample gives $\langle O\rangle_{\epsilon}=0.9409\pm0.0053$
and preserves every Gauss constraint in all shots.

To separate algorithmic complexity from provider specific comilation,
Table~\ref{tab:z2gates} lists the logical gates resources after conversion to Qiskit
before transpilation or native gates decomposition.
The table gives the qubit number $N_q=2N_s-1$, the common CX gate count $N_{\mathrm{CX}}$,
and the total unitary gate counts $N_{\mathrm{corr}}$ and $N_{\mathrm{Gauss}}$ of the two measurement circuits.
Measurements themselves are excluded.
The correlation circuit uses final Hadamard gates on the two central matter qubits to convert their $X$ measurements
into computational basis measurements, whereas the Gauss circuit applies Hadamard gates to all $N_s-1$ gauge links,
all other gates are identical.
These architecture independent counts make the growth of the logical circuits explicit without conflating it with differences between hardware compilers.

\begin{table}[!htbp]
\centering
\caption{Qiskit logical gate counts for one symmetric $Z_2$ Trotter step before hardware specific transpilation. 
$N_{\mathrm{CX}}$ is shared by the correlation and Gauss circuits.
$N_{\mathrm{corr}}$ and $N_{\mathrm{Gauss}}$ are their respective total unitary gate counts.}
\label{tab:z2gates}
\begin{tabular*}{\tblwidth}{@{\extracolsep{\fill}}rrrrr@{}}
\toprule
$N_s$ & $N_q$ & $N_{\mathrm{CX}}$ & $N_{\mathrm{corr}}$ & $N_{\mathrm{Gauss}}$ \\
\midrule
4  & 7  & 50  & 158 & 159 \\
6  & 11 & 82  & 257 & 260 \\
8  & 15 & 114 & 356 & 361 \\
10 & 19 & 146 & 455 & 462 \\
12 & 23 & 178 & 554 & 563 \\
14 & 27 & 210 & 653 & 664 \\
16 & 31 & 242 & 752 & 765 \\
18 & 35 & 274 & 851 & 866 \\
20 & 39 & 306 & 950 & 967 \\
\bottomrule
\end{tabular*}
\end{table}

\begin{figure}[!htbp]
  \centering
  \includegraphics[width=\linewidth]{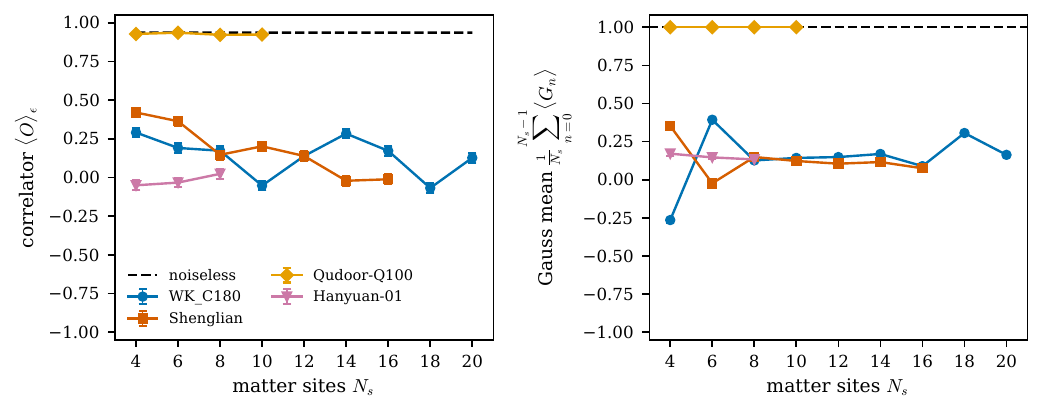}
  \caption{Left: the correlator $\langle O\rangle_\epsilon$ after one second-order Trotter step.
  Right: the mean Gauss operator expectation $\frac{1}{N_s}\sum_{n=0}^{N_s-1}\langle G_n\rangle$ for the same evolved state.
  Each cloud QPU point is a $1024$-shot sample,
  and the error bar shows the standard error. 
  The dashed curves are the noiseless Trotter values.}
  \label{fig:z2scaling}
  \end{figure}
The same \pqk{} programs were used for a size scan from $N_s=4$ to 20 in steps of two,
with 1024 shots per circuit on \texttt{WK\_C180},
\texttt{Shenglian}, \texttt{Hanyuan-01} and \texttt{Qudoor-Q100}.
The noiseless reference is nearly size independent, while the accessible range is nevertheless QPU dependent.
The 20-qubit \texttt{Qudoor-Q100} accommodates only $N_s\le10$.
On \texttt{Shenglian}, the 35 and 39 qubit circuits for $N_s=18,20$ could not be mapped onto the available coupling graph.
The neutral atom \texttt{Hanyuan-01} processor returned the three smallest sizes,
while the larger size jobs failed in compilation or execution for a long waiting time before the provider reported failure,
and no more specific circuit level diagnostic was returned.

The hardware results shown in Fig.~\ref{fig:z2scaling} separate clearly by QPUs.
\texttt{Qudoor-Q100} yields correlators in the range $0.922$--$0.936$ at its four accessible sizes,
in close agreement with the noiseless reference.
Moreover, all shots across these four Gauss experiments satisfy local constraint simultaneously.
The other QPUs exhibit substantially larger deviations.
On \texttt{Shenglian}, the correlator decreases from $0.420\pm0.028$ at $N_s=4$ to values consistent with zero at $N_s=14,16$,
and the simultaneous Gauss satisfying fraction drops from $32.4\%$ at $N_s=4$ to $1.37\%$ at $N_s=6$,
and vanishes in the samples from $N_s=12$ onward.
\texttt{WK\_C180} shows no comparably consistent correlation signal, with values between $-0.069$ and $0.290$ across the scan.
The three returned \texttt{Hanyuan-01} correlators are likewise consistent with zero within errors,
while their mean Gauss operator expectations decrease from $0.171$ to $0.133$.

These results demonstrate that a single \pqk{} source code preserves the logical construction of a nontrivial Hamiltonian simulation
while exposing substantial differences between hardware executions.
They should be interpreted as evidence of program portability, rather than a serious general ranking of the quantum processors performance.
The correlator characterizes only one selected observable and does not determine the fidelity of the full time evolved state.
The Gauss measurements test consistency with the physical sector constraints.
Consequently, even near ideal values on \texttt{Qudoor-Q100} establish agreement only for the measured quantities.

\subsection{Representations of quantum integers}
\label{sec:quint}

The final example tests representation portability at the level of a composite quantum type rather than a Pauli observable.
A six qubit \texttt{QuInt} encapsulates both the quantum register and its integer interpretation.
Listing~\ref{lst:quint} prepares $(\ket{44} + \mathrm{e}^{i\pi/3}\ket{58})/\sqrt{2}$
and requests a measurement without exposing qubit index arithmetic or backend specific string reversal.
Computational-basis measurement probes the two integer values and their counts.

\begin{lstlisting}[style=py,caption={High-level preparation, execution and automatic integer decoding using \texttt{QuInt}.},label={lst:quint}]
from math import pi
from pyquantumkit import QProgramBuilder
from pyquantumkit.program.quint import QuInt
from pqk_run import run

def qmain(builder):
    qnum = QuInt(6, "qnum")
    builder.declare_qvars(qnum)
    qnum.create_two_value_superposition(44, 58, pi / 3)
    builder.measure(qnum)

program = QProgramBuilder()
program.build(qmain)
result = run(program)
print(result.provider, result.backend, result.protocol, result.interpreted)
\end{lstlisting}

The pair $\{44,58\}$ is deliberately chosen to be asymmetric under bit reversal.
Because $44=(101100)_2$ and $58=(111010)_2$, qiskit Aer and OriginQ (\texttt{protocol="r"})
emit \texttt{"101100"} and \texttt{"111010"},
whereas local Quafu (\texttt{protocol="l"}) emits \texttt{"001101"} and \texttt{"010111"}.
A fixed parser applied without protocol metadata would therefore decode the latter as 13 and 23.
Instead, all three local simulators return only 44 and 58 after protocol assisted normalization.

The same behavior is preserved on \texttt{Qudoor-Q100}, where all 1024 shots decode to one of the two intended integers,
with with $497$ occurrences of $44$ and $527$ of $58$.
On \texttt{Shenglian}, by contrast, the distribution contains 31 distinct integers.
The intended values remain the two most frequent outcomes,
but together account for only $690/1024\approx67.4\%$ of the sample.
A simple bit reversal would exchange the target pair for $\{13,23\}$
and cannot account for this broader distribution.
The example thus verifies that the typed result path preserves integer semantics across opposite bit-order conventions,
while it does not by itself distinguish state preparation, gate execution and readout errors.

\section{Discussion and limitations}
\label{sec:discussion}

The adapter-based architecture is not restricted to the quantum software frameworks and QPU providers evaluated in this work. A new quantum programming framework can be supported by registering a translation adapter for circuit declaration, gate and measurement application, execution, and bit-order conventions, without modifying the core IR or the high-level quantum types. 
Quantum cloud providers can likewise be integrated by implementing their authentication, device selection, job submission and polling, and result normalization interfaces. Although we could not access IBM's quantum cloud platform and therefore did not validate hardware execution on that service, the existing Qiskit circuit-lowering path provides a direct basis for an IBM Quantum execution adapter. Other cloud platforms, such as IQM Resonance, can be supported through the same extension mechanism. Their absence from the present hardware evaluation therefore reflects service access constraints rather than an inherent architectural incompatibility.

The simulation and hardware studies establish cross-platform portability across the supported gate set, composite quantum types and cloud QPU providers, within the following well-defined architectural scope and limitations:

\begin{itemize}
  \item \textbf{Division of responsibility with hardware transpilers.}
  \pqk{} guarantees logical unitary equivalence at the \texttt{CircuitIO} boundary and semantic invariance of decoded outputs, while intentionally delegating layout selection, SWAP routing, native basis decomposition and pulse scheduling to each backend SDK or cloud compiler. Consequently, physical circuit depth and gate counts vary across architectures (e.g., all-to-all trapped-ion connectivity versus planar superconducting lattices), and the hardware evaluation constitutes a realistic end-to-end portability and observational characterization study rather than an isolated metrological ranking of bare physical gates.
  
  \item \textbf{Scalability of exact verification.}
  Exact unitary equivalence is checked symbolically with \texttt{SymPy} or numerically with \texttt{NumPy}. For an $n$-qubit circuit, both approaches manipulate $2^n \times 2^n$ unitary matrices, so their memory and runtime costs grow exponentially with $n$. In practice, these exact checks are therefore restricted to modular subcircuits and unit tests with small number of qubits. For wider circuits, we do not claim exact unitary verification, instead we may validate circuit behavior using simulator sampling, conserved quantities (such as Gauss-law), and analytically known limiting cases.
  
  \item \textbf{Static circuit model.}
  The current IR and \texttt{QProgramBuilder} target static quantum circuits terminated by a single measurement stage. Supporting mid-circuit measurement, real-time classical feed-forward (OpenQASM~3.0) and error-mitigation passes within the same typed return-path abstraction represents a natural direction for future releases.
\end{itemize}

Despite these limitations, decoupling scientific program semantics from backend execution delivers immediate methodological value for computational physics. First, eliminating per-platform source rewrites removes a pervasive source of human transcription and bit-indexing bugs. Second, normalizing heterogeneous cloud schemas and recording task provenance alongside bit-order metadata make positive runs, noisy degradations within a single unified workflow. Third, the absence of a statistically significant monotonic association between published chip metrics and executed circuit accuracy across QPUs underscores why lightweight, portable application-level benchmarks are essential complements to vendor calibration tables.

\section{Conclusion}
\label{sec:conclusion}

We have presented \pqk{} and its unified execution engine \texttt{pqk\_run}, an open-source Python framework that enables a single unmodified quantum program to be constructed, algebraically verified, exported and executed across heterogeneous software frameworks and physical quantum processors while preserving end-to-end program semantics. By pairing a platform-neutral intermediate representation (\texttt{CircuitIO}) and composable Python-native quantum data structures on the forward path with schema- and endianness-normalized result decoding on the return path, \pqk{} separate domain-level physics models from SDK dialects and inconsistent cloud result formats.

Across exact analytical references, three local SDK simulators and 14 physical quantum processors spanning superconducting, photonic, trapped-ion and neutral-atom architectures on five cloud platforms, \pqk{} maintained consistent forward and backward semantics across GHZ state preparation, quantum kernel estimation, transverse-field Ising model evolution, $\mathbb{Z}_2$ lattice gauge theory and quantum integer representation. Rather than obscuring hardware noise or compiler differences, \pqk{} makes their physical effects cleanly measurable from a single unified program representation, providing a practical, extensible foundation for reproducible cross-architecture quantum computing research.

\section*{Acknowledgements}
This work was supported by the Ye Minghan Fund under Grant No. X21520610 and by the National High Energy Physics Science Data Center. The authors thank the operators of Origin Quantum, BAQIS Quafu, China Telecom TianYan, China Mobile WuYue and Open Quantum for providing access to their publicly available quantum processors. During the preparation of this work the authors used Kimi K3.1 Pro and Grok 4.7 to assist with language polishing and the preparation of auxiliary test scripts.

\section*{Declaration of competing interest}
The authors declare that they have no known competing financial interests or personal relationships that could have appeared to influence the work reported in this paper.

\section*{Data availability}
The source code of \pqk{} and \texttt{pyquantumkit-run} is openly available under the MIT license at \url{https://github.com/hiquarc/PyQuantumKit} and \url{https://github.com/hiquarc/pyquantumkit-run}. 
The documentation is availalbe at \url{https://pyquantumkit.readthedocs.io/en/}.
Data and benchmark scripts supporting the findings of this study can be provided upon request.

\printcredits

\bibliographystyle{model1-num-names}
\bibliography{references}

\end{document}